\documentclass[letterpaper,journal]{IEEEtran}
\usepackage[T1]{fontenc}
\usepackage{amsmath,amssymb,cite,graphicx}
\makeatletter
\renewcommand{\section}{\@startsection{section}{1}{\z@}%
  {1.85ex plus .45ex minus .3ex}{.55ex plus .2ex}%
  {\normalfont\normalsize\centering\scshape}}
\renewcommand{\subsection}{\@startsection{subsection}{2}{\z@}%
  {1.6ex plus .35ex minus .25ex}{.5ex plus .2ex}%
  {\normalfont\normalsize\itshape}}
\makeatother

\newtheorem{definition}{Definition}
\newtheorem{theorem}{Theorem}
\newtheorem{corollary}{Corollary}
\newcommand{\hT}{\mathrm H}
\newcommand{\tT}{\mathrm T}
\newcommand{\RR}{\mathbb R}
\newcommand{\CC}{\mathbb C}
\newcommand{\Id}{\mathrm I}
\newcommand{\rank}{\operatorname{rank}}
\newcommand{\ran}{\operatorname{ran}}
\newcommand{\tr}{\operatorname{tr}}
\newcommand{\diag}{\operatorname{diag}}
\newcommand{\Herm}{\operatorname{Herm}}
\newcommand{\snorm}[1]{\lVert #1\rVert^2}

\AtBeginDocument{%
  \setlength{\parskip}{0pt plus .15pt}%
  \addtolength{\abovedisplayskip}{-1.6pt}%
  \addtolength{\belowdisplayskip}{-1.6pt}%
}

\begin{document}

\title{Conditional Electromagnetic Degrees of Freedom Under Communication Constraints}
\author{Bing~Xue,~\IEEEmembership{Member,~IEEE}%
\thanks{Bing Xue is with the Department of Electronics and Nanoengineering, School of Electrical Engineering, Aalto University, Espoo, Finland. His email address is bing.xue@aalto.fi.}}
\IEEEaftertitletext{\vspace{-30pt}}
\maketitle

\begin{abstract}
A shared aperture can support sensing, imaging, or wireless power transfer alongside communication. We define conditional electromagnetic degrees of freedom as the maximum dimension of an auxiliary control subspace for which every command in a prescribed ball meets the communication and accepted-power constraints and every full-amplitude command attains a specified minimum auxiliary response. The attainable changes form an ellipsoid at a fixed communication response, and spectral bounds delimit the dimension at finite tolerance. For affine multiple-input multiple-output channels, we bound the dimension loss and derive the first-order rate cost of retaining all modes at a fixed gain threshold. For one varied stream, we derive the exact loss at finite amplitude and an upper bound based on current overlap. Principal angles explain mode recovery for two-level auxiliary spectra. In a coupled patch array, retaining three modes by varying the weaker stream costs about 0.024~bit/s/Hz, whereas the Frobenius-ball guarantee requires at least 0.436~bit/s/Hz. In resistive-sheet simulations, the mode count can increase with little change in peak auxiliary power.
\end{abstract}

\begin{IEEEkeywords}
Conditional degrees of freedom, electromagnetic controllability, wireless channels, antenna modes, accepted power.
\end{IEEEkeywords}
\vspace{-9pt}
\section{Introduction}

\IEEEPARstart{I}{ntegrated} sensing and communication (ISAC) allows an antenna array to transmit data and probe a scene using the same radio-frequency (RF) resources~\cite{liuisac2022}. In joint radar and communication beamforming, Liu \emph{et al.} design the radar transmit beampattern subject to a minimum signal-to-interference-plus-noise ratio (SINR) at each communication user~\cite{liuradar2020}. For point and extended targets, optimizing the transmit covariance gives the tradeoff between the Cram\'er--Rao bound (CRB) for estimation and the communication rate~\cite{hua2024}. Xiong \emph{et al.} examine how spatial power allocation and waveform randomness affect this tradeoff in vector Gaussian channels~\cite{xiong2023}. For a continuous aperture, Zhao \emph{et al.} derive achievable communication and sensing rate regions by optimizing the distributed currents~\cite{zhao2026}. For extended targets, Liu and Li show that the optimal transmit covariance can have finite rank even when the illumination operator has infinite rank~\cite{liucapa2026}.

The same transmitted fields can also deliver RF power~\cite{clerckx2019}. Zhang and Ho derive the rate--energy boundary for multiple-antenna broadcasting to separate information and energy receivers~\cite{zhangho2013}. With radar sensing included, Chen \emph{et al.} characterize the achievable tradeoff among communication rate, harvested energy, and estimation CRB~\cite{cheniscpt2024}. In a multiuser setting, the beamformers can be chosen to improve target estimation while meeting communication and energy harvesting requirements at several receivers~\cite{zhouiscpt2024}. Hunt \emph{et al.} use frequency-dependent radiation patterns of a metamaterial aperture to reconstruct a scene from scattered fields~\cite{hunt2013}. Wang \emph{et al.} demonstrate inverse synthetic aperture radar imaging and wireless communication using a common phased-array transmitter and a dual-function waveform~\cite{wangimaging2025}.

These performance regions describe the operating points attainable with a given transmitter. Attiah and Yu bound the minimum number of downlink beamformers needed for optimal estimation under user SINR constraints~\cite{attiah2026}. With uncertain mutual coupling, the beamformers can be designed to meet these constraints over a set of coupling errors~\cite{maeng2026robust}. Another approach places a sensing waveform in the null space of the communication channel~\cite{lee2026spatial}. In radar and communication coexistence, Babaei \emph{et al.} improve direction estimation by expanding the radar projection subspace and allowing some interference at the communication receivers~\cite{babaei2013}. These results leave open how many auxiliary current directions can be combined independently while meeting a prescribed rate and power budget for every command in a given ball.

The spatial bandwidth of a scattered field and the extent of the observation region set the number of field degrees of freedom that can be resolved~\cite{bucci1989}. For scalar wave propagation between two volumes, Miller obtains orthogonal channels and their coupling strengths from the propagation operator~\cite{miller2000}. Poon \emph{et al.} relate the spatial degrees of freedom of multiple-input multiple-output (MIMO) channels to antenna geometry and angular spread~\cite{poon2005}. In the short-wavelength limit, Gustafsson relates the effective number of radiation modes to the shadow area of a structure~\cite{gustafsson2025}. The mutual shadow area gives a similar estimate for propagation between electrically large regions~\cite{gustafssonshadow2025}. In a Gaussian MIMO link, the channel gains and transmit-power budget determine the capacity~\cite{telatar1999}. Ehrenborg \emph{et al.} use antenna energy modes to bound the spectral efficiency of bandwidth-constrained MIMO antennas in isotropic multipath~\cite{ehrenborg2021}. Kuang \emph{et al.} bound channel coupling strengths and information capacity for source and receive regions that can be separated by a spherical surface~\cite{kuang2025}.

\begin{figure}[t]
\centering
\includegraphics[width=\columnwidth]{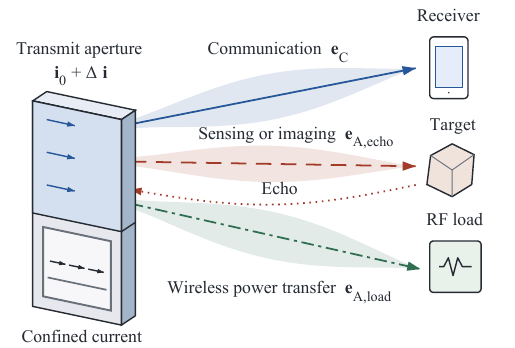}
\caption{Shared transmitter serving a communication receiver, illuminating an imaging target, and delivering RF power to a load. The cutaway shows an ideally shielded region where a confined current can change a local field.}
\label{fig:auxiliary-concept}
\end{figure}

For an aperture already serving a communication link, a change in the current can alter both the received signal and the accepted power. Even two systems with the same tradeoff between rate and peak auxiliary power can differ in the number of independently controllable responses, as shown in Section~\ref{sec:rate}. Fig.~\ref{fig:auxiliary-concept} illustrates the operating condition. The reference current $\mathbf i_0$ establishes the link, and the auxiliary current $\Delta\mathbf i$ varies the response $\mathbf e_A$ subject to a tolerance on the communication output $\mathbf e_C$ or a minimum rate. We call the responses \emph{independently controllable} if their complex coefficient vector can be chosen anywhere in a prescribed ball and every such choice meets the communication and accepted-power requirements. To count usable directions, we also require the smallest squared auxiliary response over commands at the full radius to meet a prescribed threshold.

\looseness=1\relax We use the spectra of power-normalized observation operators to characterize the auxiliary directions. The attainable responses form an ellipsoid when the communication response is held fixed, and spectral bounds delimit the dimension at finite tolerance. For an affine MIMO channel with fixed signaling, we bound the dimension lost under a rate constraint. Within a fixed control space that meets the power budget, only the last mode can incur a first-order rate loss as the command radius decreases at a fixed gain threshold. When we vary only one stream, the geometry of the received field determines the loss at finite amplitude. Principal angles relate mode recovery to the relative orientation of the receive null space and the strong auxiliary directions. We examine these predictions with full-wave calculations on a resistive sheet and a coupled patch array and compare independently driven and single-feed structures.

Section~\ref{sec:system} specifies the electromagnetic and communication models. Sections~\ref{sec:exact} and~\ref{sec:rate} characterize the conditional dimension under response and rate requirements, respectively. Section~\ref{sec:numerics} examines the theory in normalized current models and full-wave simulations, followed by the conclusions in Section~\ref{sec:conclusion}.

\looseness=1\relax \noindent\textit{Notation}\quad Bold uppercase and lowercase letters denote matrices and vectors, respectively, with vectors taken as columns unless specified as rows. The superscripts $(\cdot)^{\hT}$, $(\cdot)^{\tT}$, and $(\cdot)^\dagger$ denote conjugate transpose, transpose, and the Moore--Penrose inverse. The sets $\RR^{m\times n}$ and $\CC^{m\times n}$ contain real and complex matrices. We write $\Id_d$ for the identity of size $d$, $\ker$ for the null space, and $\ran$ for the range. The norms $\|\cdot\|$, $\|\cdot\|_2$, and $\|\cdot\|_F$ are Euclidean, matrix spectral, and Frobenius norms. For Hermitian matrices, $\mathbf M\preceq\mathbf N$ and $\mathbf M\prec\mathbf N$ mean that $\mathbf N-\mathbf M$ is positive semidefinite and positive definite, respectively. The Hermitian part is $\Herm(\mathbf M)=(\mathbf M+\mathbf M^{\hT})/2$, and matrix square roots are positive semidefinite. Hermitian eigenvalues $\lambda_k$ and singular values $\sigma_k$ are ordered nonincreasingly. \mbox{For Hermitian $\mathbf M$, $n_{\ge t}(\mathbf M)=\#\{k:\lambda_k(\mathbf M)\ge t\}$} counts eigenvalues with multiplicity. For real $t$, $(t)_+=\max\{t,0\}$.

\section{Electromagnetic and Communication Models}
\label{sec:system}

\subsection{Currents, Channel Operators, and Output Metrics}

At a fixed angular frequency $\omega$ in radians per second, we use the time convention $e^{-j\omega t}$ and root-mean-square (RMS) phasors, with $j^2=-1$. The coefficient vector $\mathbf i\in\CC^n$ represents the current in the chosen transmit space of dimension $n$. The index $\nu\in\{C,A\}$ denotes communication or auxiliary output, and $m_\nu$ is the corresponding output dimension. Define
\begin{equation}
\mathbf e_\nu=\mathbf H_\nu\mathbf i,\qquad
\mathbf H_\nu
=\mathbf W_\nu^{1/2}\mathbf L_\nu\mathcal P_\nu\mathbf B_T
\in\CC^{m_\nu\times n}.
\label{eq:channel}
\end{equation}
Here $\mathbf B_T$ synthesizes the current distribution, $\mathcal P_\nu$ propagates the field through the prescribed environment, $\mathbf L_\nu$ extracts outputs or applies the prescribed receiver processing, and $\mathbf W_\nu\succeq0$ sets the observation weights. The same operators can be obtained by calibrated measurements.

The choice of $\mathbf H_A$ specifies the auxiliary task. Examples include weighted electric or magnetic fields over a near-field region, complex sensing echoes from a fixed linear scattering scene, and power-normalized outputs at passive loads or guided ports.

\subsection{Reference State and Physical Power Budget}

Let $\mathbf i_0$ produce the prescribed communication response $\mathbf c_0$. With the auxiliary current $\Delta\mathbf i$ defined as the change from this reference, we have
\begin{equation}
\mathbf H_C\mathbf i_0=\mathbf c_0,\qquad \mathbf i=\mathbf i_0+\Delta\mathbf i .
\label{eq:reference}
\end{equation}
By linearity, the output at the reference is $\mathbf e_{\nu,0}=\mathbf H_\nu\mathbf i_0$ and its change is $\Delta\mathbf e_\nu=\mathbf H_\nu\Delta\mathbf i$. The average real power accepted at the chosen reference plane is
\begin{equation}
P_{\rm acc}(\mathbf i)=\mathbf i^{\hT}\mathbf R\mathbf i,\qquad
\mathbf R=\mathbf R_{\rm rad}+\mathbf R_{\rm loss}\succeq0.
\label{eq:metric}
\end{equation}
The matrix $\mathbf R_{\rm rad}\succeq0$ accounts for power leaving through the exterior radiation channels. The term $\mathbf R_{\rm loss}$ accounts for the remainder of the real-power balance at that boundary, including material dissipation and power drawn by fixed passive loads. For wireless power transfer, $\mathbf H_A=\mathbf R_L^{1/2}\mathbf T_L$ maps the transmit current to a power-normalized load response. Here $\mathbf T_L$ maps to terminal currents and $\mathbf R_L\succeq0$ is the load resistance matrix~\cite{kurs2007}. Although the threshold applies to the power from $\Delta\mathbf i$ alone, the total delivered power $\|\mathbf e_{A,0}+\Delta\mathbf e_A\|^2$ includes its coherent addition to the reference response.

For $\mathbf R\succ0$ on the modeled current space, define the power-normalized quantities
\begin{equation}
\mathbf x=\mathbf R^{1/2}\mathbf i,\qquad
\mathbf G_\nu=\mathbf H_\nu\mathbf R^{-1/2},\qquad
\mathbf K_\nu=\mathbf G_\nu^{\hT}\mathbf G_\nu .
\label{eq:normalization}
\end{equation}
Then $P_{\rm acc}=\snorm{\mathbf x}$ and $\mathbf e_\nu=\mathbf G_\nu\mathbf x$, so for $\|\mathbf u\|=1$, $\mathbf u^\hT\mathbf K_\nu\mathbf u$ is the squared response per watt. If $\ker\mathbf R\subseteq\ker\mathbf H_C\cap\ker\mathbf H_A$, the construction applies on the quotient by $\ker\mathbf R$.

Write $\mathbf x_0=\mathbf R^{1/2}\mathbf i_0$, $\Delta\mathbf x=\mathbf x-\mathbf x_0$, and $P_0=\snorm{\mathbf x_0}$. The prescribed reference satisfies $P_0\le P_{\max}$, where $P_{\max}$ is the total accepted-power budget. Let $\epsilon_C\ge0$ be the squared communication tolerance and $\eta_A>0$ the minimum squared auxiliary response. The communication and power limits apply throughout the command ball, and the auxiliary threshold applies only at full amplitude. The constraints are
\begin{align}
\snorm{\mathbf G_C\Delta\mathbf x}&\le\epsilon_C,\qquad
\snorm{\mathbf G_A\Delta\mathbf x}\ge\eta_A,\label{eq:io}\\
P_{\rm acc}(\mathbf i)
&=P_0+2\Re(\mathbf x_0^{\hT}\Delta\mathbf x)
      +\snorm{\Delta\mathbf x}\le P_{\max}.
\label{eq:total}
\end{align}
The two thresholds have the units of the corresponding squared outputs, whereas accepted power is in watts. The middle term in \eqref{eq:total} accounts for coherent addition to the reference current.

\subsection{End-to-End Link and Receiver Model}

For a single-user Gaussian link with $m_s$ precoded streams, the data-bearing baseband current at symbol time $t$ is
\begin{equation}
\mathbf i_{\rm data}(t;\mathbf z)=\sum_{k=1}^{m_s}
  [\mathbf i_{0,k}+\Delta\mathbf i_k(\mathbf z)]s_k(t).
\label{eq:command-current}
\end{equation}
The auxiliary command $\mathbf z$ sets the change $\Delta\mathbf i_k(\mathbf z)$ from reference column $\mathbf i_{0,k}$ for data symbol $s_k(t)$. We choose the command independently of the data and hold it fixed throughout each coding block. The receiver knows the effective channel for that block.

A separately generated auxiliary waveform can contribute a current $\mathbf i_{\rm sep}(t;\mathbf z)$, giving the total current $\mathbf i=\mathbf i_{\rm data}+\mathbf i_{\rm sep}$. The accepted-power budget applies to this sum. The link model below applies when the added waveform has zero residual contribution after receiver processing, for example through spatial nulling or exact cancellation of a known waveform. A residual contribution requires an interference model.

Let $\theta$ specify the transmit state and receiver processing. With $m_{\rm rx}$ processed observations, $\mathbf y=\mathbf H_{\rm link}(\theta)\mathbf s+\mathbf n$, where $\mathbf H_{\rm link}(\theta)\in\CC^{m_{\rm rx}\times m_s}$. The symbol vector $\mathbf s=[s_1,\ldots,s_{m_s}]^\tT$ and noise $\mathbf n$ are independent zero-mean proper Gaussian vectors with covariances $\mathbf Q\succeq0$ and $\boldsymbol\Sigma_n\succ0$, respectively.

The rate in bit/s/Hz is~\cite{telatar1999}
\begin{align}
\mathbf H_{\rm w}&=\boldsymbol\Sigma_n^{-1/2}
                   \mathbf H_{\rm link}(\theta)\mathbf Q^{1/2},\nonumber\\
r(\theta,\mathbf Q)&=\log_2\det(\Id_{m_{\rm rx}}
                                  +\mathbf H_{\rm w}\mathbf H_{\rm w}^{\hT}).
\label{eq:rate}
\end{align}
At fixed $\theta$, maximizing \eqref{eq:rate} over covariances allowed by the power budget gives the link capacity. For the rate guarantees, we fix the receiver, noise covariance, and $\mathbf Q$. If $\mathbf Q$ is singular, we work in its range and count only active streams in $m_s$. For precoder control alone, let $\mathbf I_{\rm tx}$ collect the current columns $\mathbf i_{0,k}+\Delta\mathbf i_k(\mathbf z)$ in \eqref{eq:command-current}. With $\mathbf X=\mathbf R^{1/2}\mathbf I_{\rm tx}\mathbf Q^{1/2}$ and $\mathbf x=\operatorname{vec}(\mathbf X)$, the symbol-averaged accepted power is $\|\mathbf x\|^2=\|\mathbf X\|_F^2$. If $\mathbf G_{A,\rm col}$ acts on one column, then $\mathbf G_A=\Id_{m_s}\otimes\mathbf G_{A,\rm col}$ acts on the stack. Here $n$ and $m_A$ denote the stacked input and output dimensions.

\section{Conditional Dimension Under Response Constraints}
\label{sec:exact}

\subsection{Algebraic Existence}

The auxiliary current leaves the communication response in \eqref{eq:reference} unchanged and produces a nonzero auxiliary response when $\mathbf H_C\Delta\mathbf i=\mathbf 0$ and $\mathbf H_A\Delta\mathbf i\ne\mathbf 0$.
The image $\mathbf H_A(\ker\mathbf H_C)$ is the space of auxiliary variations that preserve the communication response. A useful direction exists precisely when the complex dimension $d_{\rm alg}$ of this image is positive.

\begin{theorem}[Conditional rank identity]
\label{thm:rank}
For any matrix $\mathbf B_C$ with columns forming a basis of $\ker\mathbf H_C$,
\begin{equation}
d_{\rm alg}=\rank(\mathbf H_A\mathbf B_C)
=\rank\begin{bmatrix}\mathbf H_C\\ \mathbf H_A\end{bmatrix}
 -\rank(\mathbf H_C).
\label{eq:rank}
\end{equation}
\end{theorem}
\begin{IEEEproof}
Since $\ran(\mathbf H_A\mathbf B_C)=\mathbf H_A(\ker\mathbf H_C)$, rank--nullity gives $d_{\rm alg}=\dim\ker\mathbf H_C-\dim(\ker\mathbf H_C\cap\ker\mathbf H_A)$.
The intersection is the kernel of the stacked operator, yielding \eqref{eq:rank}.
\end{IEEEproof}

If the complete complex field is preserved on an open subset of a connected, homogeneous, source-free exterior, unique continuation forces the field change to vanish throughout that exterior~\cite{colton2019}. A confined response can be controlled by a current in $\ker\mathbf H_C\cap\ker\mathbf R_{\rm rad}$ with a nonzero auxiliary projection~\cite{devaney1973}. For a bounded source in a connected homogeneous exterior, zero power in the complete outgoing far field implies zero field change in that exterior by Rellich uniqueness and continuation.

\subsection{Power-Constrained Reachable Set}
\label{sec:reachable-set}

The minimum-power current for the prescribed communication response is obtained as
\begin{align}
\mathbf x_\star&=\mathbf G_C^\dagger\mathbf c_0,
& P_\star&=\snorm{\mathbf x_\star},\nonumber\\
P_{\rm rem}&=P_{\max}-P_\star.
\label{eq:budget}
\end{align}
Here $P_\star$ is the accepted power of $\mathbf x_\star$, and $P_{\rm rem}$ is the remaining power. Let $d_C=\dim_{\CC}(\ker\mathbf G_C)$ and let $\mathbf N_C\in\CC^{n\times d_C}$ have orthonormal columns spanning that kernel. Write $\mathbf S_A=\mathbf G_A\mathbf N_C$ and $\mathbf z_0=\mathbf N_C^\hT(\mathbf x_0-\mathbf x_\star)$.

\begin{theorem}[Exact auxiliary response ellipsoid]
\label{thm:ellipsoid}
At a feasible reference $\mathbf x_0$, the auxiliary response changes that preserve $\mathbf c_0$ under the power budget $P_{\max}$ form the set
\begin{equation}
\mathcal E_A(\mathbf x_0)
=\{\mathbf S_A(\mathbf z-\mathbf z_0):
             \snorm{\mathbf z}\le P_{\rm rem}\}.
\label{eq:ellipsoid}
\end{equation}
The ellipsoid has center $-\mathbf S_A\mathbf z_0$ and, for $P_{\rm rem}>0$, nonzero semiaxis lengths $\sqrt{P_{\rm rem}}\sigma_k(\mathbf S_A)$.
\end{theorem}
\begin{IEEEproof}
Each exact communication state is $\mathbf x=\mathbf x_\star+\mathbf N_C\mathbf z$ with $\mathbf z\in\CC^{d_C}$. Since $\mathbf N_C^\hT\mathbf x_\star=\mathbf 0$, $\|\mathbf x\|^2=P_\star+\|\mathbf z\|^2$. The response change is $\mathbf G_A(\mathbf x-\mathbf x_0)=\mathbf S_A(\mathbf z-\mathbf z_0)$. The singular value decomposition of $\mathbf S_A$ maps the radius-$\sqrt{P_{\rm rem}}$ ball to the ellipsoid in \eqref{eq:ellipsoid}.
\end{IEEEproof}

The eigenvalues $\gamma_k=\lambda_k(\mathbf S_A^\hT\mathbf S_A)=\sigma_k^2(\mathbf S_A)$, with the singular values padded by zeros if needed,
are the conditional squared response gains per watt.

\begin{definition}[Effective residual degrees of freedom]
With the reference set to $\mathbf x_\star$ and with $\eta_A>0$, define
\begin{equation}
d_{\rm eff}(P_{\rm rem},\eta_A)
=\#\{k:P_{\rm rem}\gamma_k\ge\eta_A\}\le d_{\rm alg}.
\label{eq:effective}
\end{equation}
\end{definition}
On the span of the counted right singular directions, every command of norm $\sqrt{P_{\rm rem}}$ reaches the threshold because the output directions are orthogonal and the weakest counted gain satisfies \eqref{eq:effective}.

\subsection{Finite Communication Tolerance}
\label{sec:bounds}

Let $\mathbf V\in\CC^{n\times d}$ be an orthonormal basis of a $d$-dimensional current subspace, and let $\rho>0$ denote the command radius in $\sqrt{\mathrm W}$. Each column $\mathbf v_j$ produces an auxiliary response $\mathbf a_j=\mathbf G_A\mathbf v_j\in\CC^{m_A}$ per unit normalized current amplitude. The coefficients of the command $\mathbf z=[z_1,\ldots,z_d]^{\tT}\in\CC^d$ set the amplitude and phase of these directions. The normalized auxiliary current is $\Delta\mathbf x=\mathbf V\mathbf z$, with response
\begin{equation}
\Delta\mathbf e_A=\mathbf G_A\mathbf V\mathbf z=\sum_{j=1}^{d}z_j\mathbf a_j .
\label{eq:auxiliary-command}
\end{equation}

\begin{definition}[Independently controllable auxiliary responses]
\label{def:independent-auxiliary}
The $d$ response directions in \eqref{eq:auxiliary-command} are independently controllable at radius $\rho$ if every $\|\mathbf z\|\le\rho$ satisfies the communication tolerance in \eqref{eq:io} and the total-power constraint \eqref{eq:total}, and every $\|\mathbf z\|=\rho$ satisfies the auxiliary threshold in \eqref{eq:io}.
\end{definition}
The positive threshold $\eta_A$ excludes any nonzero command in the kernel of $\mathbf G_A\mathbf V$, since that command could be scaled to the sphere without producing a response. Hence $\mathbf G_A\mathbf V$ has full column rank and each attainable response change has a unique coefficient vector. The allowed communication gain and the required auxiliary gain per watt are $t_C=\epsilon_C/\rho^2$ and $t_A=\eta_A/\rho^2$, respectively.
The two response requirements are then equivalent to
\begin{equation}
\mathbf V^{\hT}\mathbf K_C\mathbf V\preceq t_C\Id_d,\qquad
\mathbf V^{\hT}\mathbf K_A\mathbf V\succeq t_A\Id_d.
\label{eq:subspace-io}
\end{equation}
For $d>0$, these tests read $\lambda_1(\mathbf V^\hT\mathbf K_C\mathbf V)\le t_C$ and $\lambda_d(\mathbf V^\hT\mathbf K_A\mathbf V)\ge t_A$. The maximum accepted power over the command ball is
\begin{equation}
\max_{\|\mathbf z\|\le\rho}\snorm{\mathbf x_0+\mathbf V\mathbf z}
=P_0+\rho^2+2\rho\|\mathbf V^{\hT}\mathbf x_0\|.
\label{eq:worst-power}
\end{equation}
A maximizing command is $\mathbf z=\rho\mathbf V^\hT\mathbf x_0/\|\mathbf V^\hT\mathbf x_0\|$ for $\mathbf V^\hT\mathbf x_0\ne\mathbf 0$. Any $\|\mathbf z\|=\rho$ maximizes the power when $\mathbf V^\hT\mathbf x_0=\mathbf 0$. If $P_{\max}\ge P_0+\rho^2$, define
\begin{equation}
b_0=\frac{P_{\max}-P_0-\rho^2}{2\rho},\qquad
\mathbf K_0=\mathbf x_0\mathbf x_0^{\hT}.
\label{eq:margin}
\end{equation}
The total-power test bounds $\|\mathbf V^\hT\mathbf x_0\|$ by $b_0$, or equivalently
\begin{equation}
\mathbf V^{\hT}\mathbf K_0\mathbf V\preceq b_0^2\Id_d .
\label{eq:subspace-power}
\end{equation}

\begin{definition}[Conditional electromagnetic degrees of freedom]
Let $D_\rho(\epsilon_C,\eta_A,P_{\max};\mathbf x_0)$, abbreviated $D_\rho$, denote the largest complex dimension of an independently controllable auxiliary response space in Definition~\ref{def:independent-auxiliary}. The test uses \eqref{eq:subspace-io} and the total-power constraint. The zero subspace is allowed, and the count is zero if $P_{\max}<P_0+\rho^2$.
\end{definition}
With $\epsilon_C=0$ and $\mathbf x_0=\mathbf x_\star$, setting $\rho^2=P_{\rm rem}>0$ recovers $d_{\rm eff}$ in \eqref{eq:effective}. For a fixed reference, $D_\rho$ is nondecreasing in $\epsilon_C$ and $P_{\max}$ and nonincreasing in $\eta_A$.

Let $\mathbf P_C(t_C)$ project orthogonally onto the span of eigenvectors of $\mathbf K_C$ with eigenvalues at most $t_C$. Choose $E\subseteq\ran\mathbf P_C(t_C)$ with orthonormal basis matrix $\mathbf Q_E\in\CC^{n\times\dim E}$ satisfying $\mathbf Q_E^{\hT}\mathbf K_0\mathbf Q_E\preceq b_0^2\Id_{\dim E}$. One such space is $\ran\mathbf P_C(t_C)\cap\mathbf x_0^\perp$, where $\mathbf x_0^\perp$ is the orthogonal complement of the reference. The eigenvalues of $\mathbf Q_E^\hT\mathbf K_A\mathbf Q_E$ are the auxiliary gains in $E$.

\begin{theorem}[Two-sided spectral bounds]
\label{thm:bounds}
For $b_0\ge0$, define the Hermitian matrix
\begin{align}
\mathbf L(\beta,\tau)=\mathbf K_A-t_A\Id_n
 &-\beta(\mathbf K_C-t_C\Id_n)\nonumber\\
 &-\tau(\mathbf K_0-b_0^2\Id_n),
\label{eq:pencil}
\end{align}
where $\beta,\tau\ge0$ weight the communication and total-power tests, respectively. The conditional dimension satisfies
\begin{align}
n_{\ge t_A}(\mathbf Q_E^{\hT}\mathbf K_A\mathbf Q_E)
&\le D_\rho,\label{eq:lower}\\
D_\rho&\le\min_{\beta,\tau\ge0} n_{\ge0}(\mathbf L(\beta,\tau)).
\label{eq:upper}
\end{align}
\end{theorem}
\begin{IEEEproof}
For the lower bound, select the eigenvectors of $\mathbf Q_E^\hT\mathbf K_A\mathbf Q_E$ with $\lambda_k\ge t_A$. Their span in $E$ satisfies the communication and power tests by construction. For the upper bound, every feasible basis with $d>0$ satisfies $\mathbf V^\hT\mathbf L(\beta,\tau)\mathbf V\succeq 0$ at every multiplier pair. By Courant--Fischer~\cite{horn2013}, $\lambda_d(\mathbf L(\beta,\tau))\ge0$, so $d\le n_{\ge0}(\mathbf L(\beta,\tau))$. Minimizing this count gives \eqref{eq:upper}.
\end{IEEEproof}

Let $\widetilde D_\rho$ be the largest dimension satisfying \eqref{eq:subspace-io} at the same reference and radius when $\rho^2\le P_{\max}-P_0$. This budget treats the power of the auxiliary current separately from that of the reference.

\begin{corollary}[Rank-one power penalty]
\label{cor:penalty}
For $P_{\max}\ge P_0+\rho^2$,
\begin{equation}
\max\{0,\widetilde D_\rho-1\}\le D_\rho\le\widetilde D_\rho .
\label{eq:penalty}
\end{equation}
The loss of one complex dimension is attainable.
\end{corollary}
\begin{IEEEproof}
For any subspace $T$ attaining $\widetilde D_\rho$, $\dim(T\cap\mathbf x_0^\perp)\ge\widetilde D_\rho-1$. The intersection preserves both response tests and removes the power cross term, so the accepted power is at most $P_0+\rho^2\le P_{\max}$. The upper bound follows because the power test restricts the feasible subspaces.
\end{IEEEproof}

To attain the lower bound with $\widetilde D_\rho=1$, take $\mathbf G_C=[1\ 0]$, $\mathbf G_A=[0\ 1]$, and $\mathbf x_0=[1\ 1]^\tT$. With $\rho=1$, $\epsilon_C=0$, and $\eta_A=1$, the second coordinate satisfies the response tests. Its maximum accepted power is $5$, which exceeds $P_{\max}=3=P_0+\rho^2$.

Intersecting a feasible space with the kernel of an added linear observation $\mathbf L$ preserves its guarantees and loses at most $\rank\mathbf L$ complex dimensions.

\section{Rate-Constrained Auxiliary Controllability}
\label{sec:rate}

\subsection{Rate-Constrained Auxiliary Dimension}

Let $r(\mathbf x)$ be the rate at normalized state $\mathbf x$, with a channel continuous in $\mathbf x$. For a whitened channel $\mathbf H$, $r(\mathbf H)$ is \eqref{eq:rate} evaluated at $\mathbf H_{\rm w}=\mathbf H$. The reference whitened channel $\mathbf H_0$ at $\mathbf x_0$ has rate $r_0=r(\mathbf x_0)=r(\mathbf H_0)$.

\begin{samepage}
\begin{definition}[Rate-constrained conditional electromagnetic degrees of freedom]
\label{def:rate-dof}
For a prescribed reference $\mathbf x_0$, command radius $\rho$, budget $P_{\max}$, and threshold $\eta_A$, let $0\le r_{\min}\le r_0$ be the required rate. The available complex dimension is
\begin{align}
D^\star(r_{\min}) &= \max_{\mathbf V,d}\ d,\label{eq:rate-dof}\\
\text{subject to}\quad \mathbf V^\hT\mathbf V &= \Id_d,\nonumber\\
\min_{\|\mathbf z\|\le\rho} r(\mathbf x_0+\mathbf V\mathbf z)
&\ge r_{\min},\nonumber\\
\max_{\|\mathbf z\|\le\rho}\|\mathbf x_0+\mathbf V\mathbf z\|^2
&\le P_{\max},\nonumber\\
\min_{\|\mathbf z\|=\rho}\|\mathbf G_A\mathbf V\mathbf z\|^2
&\ge\eta_A .\nonumber
\end{align}
The maximization is over $d\in\{0,\ldots,n\}$ and $\mathbf V\in\CC^{n\times d}$. For $d=0$, we omit the auxiliary test and check only the rate and power at the reference. Every ball contains the zero command, so a floor above $r_0$ is infeasible.
\end{definition}
\end{samepage}

The count is nonincreasing in $r_{\min}$ because a higher floor restricts the admissible subspaces. For $1\le d\le D^\star(0)$, let $\mathcal V_d$ contain the orthonormal bases that meet the power and auxiliary tests in \eqref{eq:rate-dof}. Among these bases, the largest worst-case rate sets the smallest rate loss that allows $d$ modes,
\begin{equation}
L_d^\star(\rho)=r_0-
\max_{\mathbf V\in\mathcal V_d}\ 
\min_{\|\mathbf z\|\le\rho} r(\mathbf x_0+\mathbf V\mathbf z).
\label{eq:global-rate-loss}
\end{equation}
Continuity of the rate and compactness of the sets of bases and commands ensure that the extrema are attained. A feasible space of dimension at least $d$ contains a $d$-dimensional subspace with the same guarantees. It follows that
\begin{equation}
D^\star(r_{\min})\ge d
\quad\Longleftrightarrow\quad
L_d^\star(\rho)\le r_0-r_{\min}.
\label{eq:rate-recovery-equivalence}
\end{equation}

\subsection{Dimension Loss Under a Rate Floor}

Let $\mathcal C:\CC^n\to\CC^{m_{\rm rx}\times m_s}$ be complex linear, so the whitened channel at $\mathbf x_0+\mathbf w$ is $\mathbf H=\mathbf H_0+\mathcal C(\mathbf w)$. Fixing selected entries in the singular-vector basis of $\mathbf H_0$ prevents a rate decrease. The number of independent constraints on these entries bounds the dimension lost.

\begin{theorem}[Dimension loss under rate protection]
\label{thm:rate-dimension-loss}
Let $\mathbf H_0=\mathbf U_0\boldsymbol\Sigma_0\mathbf T_0^\hT$ be a compact singular value decomposition with rank $k>0$. Define $\mathcal L_0(\mathbf w)$ by collecting the entries $[\mathbf U_0^\hT\mathcal C(\mathbf w)\mathbf T_0]_{ij}$ for $1\le j\le i\le k$. For rate floors $0\le r_a\le r_b\le r_0$,
\begin{equation}
\max\{0,D^\star(r_a)-\rank\mathcal L_0\}
\le D^\star(r_b)\le D^\star(r_a),
\label{eq:rate-dimension-loss}
\end{equation}
where $\rank\mathcal L_0\le\min\{\rank\mathcal C,k(k+1)/2\}$. For $k=1$, the count at $r_b=r_0$ is exactly the largest auxiliary dimension satisfying the power and gain tests in $\ker\mathcal L_0$.
\end{theorem}
\begin{IEEEproof}
Write $\mathbf H$ and $\mathbf H_0$ in the unitary bases obtained by completing the reference singular vectors. A perturbation in $\ker\mathcal L_0$ leaves the leading $k$-by-$k$ block of $\mathbf H$ upper triangular with the reference diagonal. Let $\mathcal R=\{1,\ldots,m_{\rm rx}\}$ and $\mathcal S=\{1,\ldots,m_s\}$ index the rows and columns, and write $\mathbf H_{I,J}$ for the submatrix with row set $I$ and column set $J$. Applying Cauchy--Binet to $[\Id\ \mathbf H][\Id\ \mathbf H]^\hT$ gives
\[
\det(\Id+\mathbf H\mathbf H^\hT)
=1+\sum_{j=1}^{\min(m_{\rm rx},m_s)}
\sum_{\substack{I\subseteq\mathcal R,\ J\subseteq\mathcal S\\|I|=|J|=j}}
\bigl|\det\mathbf H_{I,J}\bigr|^2 .
\]
For each nonempty $I\subseteq\{1,\ldots,k\}$, upper triangularity gives $\det\mathbf H_{I,I}=\prod_{i\in I}\sigma_i(\mathbf H_0)$. Their squared moduli, together with the constant term, sum to $\prod_{i=1}^k(1+\sigma_i^2(\mathbf H_0))=\det(\Id+\mathbf H_0\mathbf H_0^\hT)$. The remaining terms are nonnegative, so $r(\mathbf H)\ge r_0$. Intersecting an admissible subspace of dimension $D^\star(r_a)$ with $\ker\mathcal L_0$ preserves its power and auxiliary requirements and removes at most $\rank\mathcal L_0$ dimensions.

For $k=1$, let $\sigma_1>0$ be the reference singular value. The rate derivative is
$\left.\frac{\mathrm d}{\mathrm dt}r(\mathbf H_0+t\mathcal C(\mathbf w))\right|_{t=0}
=\frac{2\sigma_1\Re(\mathcal L_0(\mathbf w))}{(1+\sigma_1^2)\ln 2}$.
If $\mathcal L_0(\mathbf w)\ne0$, the complex subspace also contains a phase-rotated direction $\mathbf w'$ with $\Re(\mathcal L_0(\mathbf w'))<0$. Small commands along $\mathbf w'$ violate the floor $r_0$, so the subspace must lie in $\ker\mathcal L_0$.
\end{IEEEproof}
For a rank-one reference channel, $\mathcal L_0$ contains a single complex observation. Thus maintaining the reference rate costs at most one complex dimension, even if the auxiliary current changes several receive branches and streams.

\subsection{A Rate Floor as a Communication Tolerance}

Set $m_*=\min(m_s,m_{\rm rx})$ and enclose the attainable whitened channel changes in a Frobenius ball of radius $\delta_{\rm F}$. When the communication observable stacks the entries of the whitened channel, $\delta_{\rm F}=\sqrt{\epsilon_C}$ in \eqref{eq:io}.

Let \(\boldsymbol\sigma(\mathbf H)\) collect the \(m_*\) singular values, including zeros, and put \(\boldsymbol\sigma_0=\boldsymbol\sigma(\mathbf H_0)\). By the perturbation inequality~\cite{mirsky1960}, \(\|\boldsymbol\sigma(\mathbf H)-\boldsymbol\sigma_0\|\le\|\mathbf H-\mathbf H_0\|_F\le\delta_{\rm F}\).
Conversely, any nonnegative \(\mathbf u\) with \(\|\mathbf u-\boldsymbol\sigma_0\|\le\delta_{\rm F}\) is realized, up to ordering, by replacing the reference singular values with \(\mathbf u\) in the reference bases. The minimum rate over the entire Frobenius ball is
\begin{equation}
r_{\rm ball}(\delta_{\rm F})=
\min_{\substack{\mathbf 0\le\mathbf u\le\boldsymbol\sigma_0\\
                \|\mathbf u-\boldsymbol\sigma_0\|\le\delta_{\rm F}}}
\sum_{k=1}^{m_*}\log_2(1+u_k^2).
\label{eq:joint-rate-guard}
\end{equation}
Reducing any \(u_k>\sigma_{0,k}\) to \(\sigma_{0,k}\) decreases both the rate and the perturbation norm, which gives the upper restriction on \(\mathbf u\).

For a scalar link, $\mathbf g_C=\mathbf G_C$ is the normalized receive row before whitening, with $h=\mathbf g_C\mathbf x$ and $h_0=\mathbf g_C\mathbf x_0$. Take unit symbol variance and noise standard deviation $\sigma_n>0$. For a disk of radius $\delta_C=\sqrt{\epsilon_C}$, $\min_{|h-h_0|\le\delta_C}|h|=(|h_0|-\delta_C)_+$. For $0<r_{\min}\le\log_2(1+|h_0|^2/\sigma_n^2)$, the largest squared tolerance that meets the rate floor is
\begin{equation}
\epsilon_C=
\left(|h_0|-\sigma_n\sqrt{2^{r_{\min}}-1}\right)^2 .
\label{eq:scalar-tolerance}
\end{equation}
The attainable scalar perturbations satisfy
\[
\{\mathbf g_C\mathbf V\mathbf z:\|\mathbf z\|\le\rho\}
=\{\Delta h\in\CC:|\Delta h|\le\rho\|\mathbf g_C\mathbf V\|_2\}.
\]
For a positive rate floor, the response constraint with \eqref{eq:scalar-tolerance} is therefore equivalent to the rate test in \eqref{eq:rate-dof}, so $D_\rho=D^\star$ at this tolerance. A matrix channel need not fill its enclosing Frobenius ball.

With $\mathbf g_C\ne\mathbf 0$, the scalar link uses the least power at a given rate floor when the receive magnitude is $\sigma_n\sqrt{2^{r_{\min}}-1}$ and the reference current is parallel to $\mathbf g_C^{\hT}$, by Cauchy--Schwarz. Holding the resulting coefficient fixed leaves a budget $P_{\rm rem}$ for the auxiliary current and yields a peak auxiliary power $P_{A,\rm pk}$,
\begin{align}
P_{\rm rem}(r_{\min}) &= P_{\max}-\frac{\sigma_n^2(2^{r_{\min}}-1)}{\|\mathbf g_C\|^2},\nonumber\\
P_{A,\rm pk}(r_{\min}) &= P_{\rm rem}(r_{\min})\gamma_1 .
\label{eq:rate-residual-budget}
\end{align}
These expressions apply for $P_{\rm rem}\ge0$ when the squared auxiliary response is a power. By Theorem~\ref{thm:ellipsoid}, the peak is zero if $d_C=0$, in which case we set $\gamma_1=0$. For fixed operators, a mode with $\gamma_k>0$ falls below threshold when $P_{\rm rem}<\eta_A/\gamma_k$.

Consider two current models with $\mathbf g_C=[1\ 0\ 0]$ and a common noise variance $\sigma_n^2$. Their auxiliary gain matrices are $\mathbf K_{A,1}=\diag(0,1,0.1)$ and $\mathbf K_{A,2}=\diag(0,1,0.8)$. For each feasible $r_{\min}$, the first coordinate requires at least $\sigma_n^2(2^{r_{\min}}-1)$ W. Since both gain matrices have zero gain on that coordinate and maximum gain one on its complement, the peak auxiliary power is $P_{\rm rem}(r_{\min})$ and is attained by allocating that power to the second coordinate. The two systems therefore have the same maximum rate and the same rate--peak-auxiliary-power boundary. For $P_{\rm rem}>0$, set $\rho^2=P_{\rm rem}$ and $\eta_A=0.5P_{\rm rem}$. Under exact response preservation, \eqref{eq:effective} then gives one mode for the first system and two for the second. Only the largest gain enters the peak power, whereas the weaker gains determine how many additional modes meet the threshold.

\subsection{Rate Loss for Attainable Channel Perturbations}
\label{sec:structured-rate}

Let $E\subseteq\CC^n$ be a control subspace with orthonormal basis matrix $\mathbf Q_E$. For coordinates $\mathbf w_E\in\CC^{\dim E}$, the auxiliary current $\mathbf Q_E\mathbf w_E$ produces the channel change $\mathcal C_E(\mathbf w_E)=\mathcal C(\mathbf Q_E\mathbf w_E)$. We choose $E$ so that every command of norm at most $\rho$ meets the accepted-power budget. This includes the full current space if $(\sqrt{P_0}+\rho)^2\le P_{\max}$, or $\mathbf x_0^\perp$ if $P_0+\rho^2\le P_{\max}$. The auxiliary gain condition in $E$ uses
\begin{equation}
\mathbf A=\mathbf Q_E^{\hT}\mathbf K_A\mathbf Q_E-t_A\Id_{\dim E},
\qquad p=n_{\ge0}(\mathbf A).
\label{eq:auxiliary-threshold-form}
\end{equation}
Let $F$ be the span of the eigenvectors of $\mathbf A$ with nonnegative eigenvalues. By the min--max principle~\cite{horn2013}, $p=\dim F$ is the largest dimension meeting the gain threshold. With $\mathbf V=\mathbf Q_E\mathbf V_E$ and $\mathbf V_E\in\CC^{\dim E\times d}$, \eqref{eq:global-rate-loss} restricted to $E$ becomes
\begin{equation}
L_{d,E}^\star(\rho)=
\min_{\substack{\mathbf V_E^{\hT}\mathbf V_E=\Id_d\\
                  \mathbf V_E^{\hT}\mathbf A\mathbf V_E\succeq0}}
\ \max_{\|\mathbf z\|\le\rho}
\bigl[r_0-r\bigl(\mathbf H_0+\mathcal C_E(\mathbf V_E\mathbf z)\bigr)\bigr]
\label{eq:structured-minimax}
\end{equation}
for $1\le d\le p$. The equivalence in \eqref{eq:rate-recovery-equivalence} holds for this loss and the corresponding dimension $D_E^\star(r_{\min})$. The loss in \eqref{eq:structured-minimax} depends only on channel changes that the currents can produce. The sufficient guarantee in \eqref{eq:joint-rate-guard} covers the entire enclosing ball.

For $\mathbf v\in\CC^{\dim E}$, $\mathbf v^\perp$ contains a $p$-dimensional subspace on which $\mathbf A$ is nonnegative if and only if
\begin{equation}
\mathbf v\in\mathcal K_{\mathbf A},\quad
\mathcal K_{\mathbf A}=\{\mathbf v\in\ran\mathbf A:\mathbf v^\hT\mathbf A^\dagger\mathbf v\le0\}.
\label{eq:auxiliary-normal-cone}
\end{equation}
Such a subspace must contain $\ker\mathbf A$, since adjoining the kernel preserves nonnegativity. Thus $\mathbf v\in\ran\mathbf A$. Put $\mathbf w=\mathbf A^\dagger\mathbf v$. Since $\mathbf w^\hT\mathbf A=\mathbf v^\hT$, $\mathbf w^\hT\mathbf A\mathbf w=\mathbf v^\hT\mathbf A^\dagger\mathbf v>0$ would allow us to adjoin $\mathbf w$ and obtain $p+1$ modes, contradicting \eqref{eq:auxiliary-threshold-form}.

Conversely, take $F$ if $\mathbf v=\mathbf0$. For nonzero $\mathbf v\in\mathcal K_{\mathbf A}$, $\mathbf w=\mathbf A^\dagger\mathbf v$ lies outside $F$ because the form is positive definite on $F\cap\ran\mathbf A$. Hence $(F+\operatorname{span}\{\mathbf w\})\cap\mathbf v^\perp$ has dimension at least $p$. For $\mathbf w_E=\mathbf f+\alpha\mathbf w$ in this intersection with $\mathbf f\in F$, $\mathbf w^\hT\mathbf A\mathbf w_E=0$ gives
\[
\mathbf w_E^\hT\mathbf A\mathbf w_E
=\mathbf f^\hT\mathbf A\mathbf f-|\alpha|^2\mathbf w^\hT\mathbf A\mathbf w\ge0 .
\]

\begin{theorem}[Rate loss at small command radius]
\label{thm:structured-slope}
Let $\mathbf g=(2/\ln 2)\mathcal C_E^*(\mathbf W_0\mathbf H_0)$ be the reference rate gradient in $E$, where $\mathbf W_0=(\Id+\mathbf H_0\mathbf H_0^\hT)^{-1}$ and the adjoint $\mathcal C_E^*$ uses the Frobenius inner product. Define
\begin{align}
c_+&=\|\mathbf W_0^{1/2}\mathcal C_E\|_{2\to F}^2/\ln 2, \nonumber\\
c_-&=\|\mathcal C_E\|_{2\to F}^2/(8\ln 2),
\end{align}
where $\|\cdot\|_{2\to F}$ is the induced norm from the Euclidean norm to the Frobenius norm. For $d<p$, put $g_d=0$, and for $d=p$, put $g_p=\operatorname{dist}(\mathbf g,\mathcal K_{\mathbf A})$, with Euclidean distance. Then
\begin{equation}
\max_{0\le t\le\rho}(t g_d-c_+t^2)
\le L_{d,E}^\star(\rho)\le\rho g_d+c_-\rho^2 .
\label{eq:structured-slope-bounds}
\end{equation}
For fixed $t_A$ and $E$, $\lim_{\rho\downarrow0}L_{d,E}^\star(\rho)/\rho=g_d$. If $\mathbf V_{E,\star}$ minimizes $\|\mathbf V_E^\hT\mathbf g\|$ over feasible bases, the upper bound can use $\|\mathcal C_E\mathbf V_{E,\star}\|_{2\to F}$ in place of $\|\mathcal C_E\|_{2\to F}$.
\end{theorem}
\begin{IEEEproof}
Let $\Delta\mathbf H=\mathcal C_E(\mathbf w_E)$ and $\Delta r=r(\mathbf H_0+\Delta\mathbf H)-r_0$. The tangent inequality for $\ln\det$ at $\Id+\mathbf H_0\mathbf H_0^\hT$ gives the upper bound below. For the lower bound, $f(t)=\ln(1+t^2)$ satisfies $f''(t)=2(1-t^2)/(1+t^2)^2\ge-1/4$, so $f(t)+t^2/8$ is convex. The Hermitian dilation $\mathbf D=\left[\begin{smallmatrix}\mathbf 0&\mathbf H\\\mathbf H^\hT&\mathbf 0\end{smallmatrix}\right]$ has nonzero eigenvalues $\pm\sigma_k(\mathbf H)$ for $\sigma_k(\mathbf H)>0$. Applying trace convexity to this dilation shows that $\tr(f(\mathbf D)+\mathbf D^2/8)/(2\ln 2)=r(\mathbf H)+\|\mathbf H\|_F^2/(8\ln 2)$ is convex in $\mathbf H$. The two tangent inequalities give
\[
-\frac{\|\Delta\mathbf H\|_F^2}{8\ln 2}
\le \Delta r-\Re(\mathbf g^\hT\mathbf w_E)
\le \frac{\|\mathbf W_0^{1/2}\Delta\mathbf H\|_F^2}{\ln 2}.
\]
At each radius $t$, $\min_{\|\mathbf z\|=t}\Re(\mathbf g^\hT\mathbf V_E\mathbf z)=-t\|\mathbf V_E^\hT\mathbf g\|$. Using this phase choice in the upper rate bound gives the left side of \eqref{eq:structured-slope-bounds}. The lower rate bound gives its right side for a subspace minimizing $\|\mathbf V_E^\hT\mathbf g\|$.

For $d<p$, $\dim(F\cap\mathbf g^\perp)\ge p-1$, so the minimum projection norm is zero. For $d=p$, $(\Id-\mathbf V_E\mathbf V_E^\hT)\mathbf g\in\mathcal K_{\mathbf A}$ by \eqref{eq:auxiliary-normal-cone}, so $\|\mathbf V_E^\hT\mathbf g\|\ge g_p$. Conversely, take a nearest $\mathbf v\in\mathcal K_{\mathbf A}$ to $\mathbf g$ and a feasible basis in $\mathbf v^\perp$. Then $\|\mathbf V_E^\hT\mathbf g\|\le\|\mathbf g-\mathbf v\|=g_p$. This proves the bounds and the limit.
\end{IEEEproof}

For fixed $E$ and $t_A$ with $\eta_A=\rho^2t_A$, Theorem~\ref{thm:structured-slope} gives $L_{d,E}^\star(\rho)=O(\rho^2)$ for $d<p$ and $L_{p,E}^\star(\rho)=\rho g_p+O(\rho^2)$. Since $\mathcal K_{\mathbf A}\subseteq\ran\mathbf A$, $g_p\ge\|(\Id-\mathbf A\mathbf A^\dagger)\mathbf g\|$. Thus the last mode incurs a first-order loss whenever the rate gradient has a nonzero component in $\ker\mathbf A$.

\subsection{Exact Recovery When One Stream Is Varied}
\label{sec:single-stream-recovery}

Suppose the auxiliary current varies one stream of the whitened link. Let $\mathbf u\in\CC^{m_s}$ be its unit direction and let $\mathbf C_s\in\CC^{m_{\rm rx}\times\dim E}$ map $\mathbf w_E$ to the change at the whitened receive branches. Thus $\mathcal C_E(\mathbf w_E)=(\mathbf C_s\mathbf w_E)\mathbf u^\hT$. For the fixed-stream channel $\mathbf H_\perp$, define
\begin{align}
\mathbf H_\perp&=\mathbf H_0(\Id-\mathbf u\mathbf u^\hT),&
\mathbf M&=\Id+\mathbf H_\perp\mathbf H_\perp^\hT,\nonumber\\
\mathbf a&=\mathbf M^{-1/2}\mathbf H_0\mathbf u,&
\mathbf B&=\mathbf M^{-1/2}\mathbf C_s .
\end{align}
In a stream basis beginning with $\mathbf u$, the determinant lemma gives
\begin{align}
r(\mathbf H_0+\mathcal C_E(\mathbf w_E))
&=r_\perp+\log_2(1+\|\mathbf a+\mathbf B\mathbf w_E\|^2),\nonumber\\
r_\perp&=\log_2\det\mathbf M .
\label{eq:single-stream-rate}
\end{align}
The fixed streams alone guarantee $r_\perp$, so all $p$ modes are available for $r_{\min}\le r_\perp$. For a given $S=\ran\mathbf V_E$, the effective received fields $\mathbf e=\mathbf a+\mathbf B\mathbf w_E$ produced by the command ball fill an ellipsoid $\mathcal E_S$ centered at $\mathbf a$. By \eqref{eq:single-stream-rate}, the point closest to the origin gives the lowest rate. Since the center remains fixed as $S$ varies, we seek the subspace for which the ellipsoid lies farthest from the origin.

Let $\mathcal S_p$ comprise the subspaces admitted by \eqref{eq:structured-minimax} for $d=p$, and let $\mathbf P_S=\mathbf V_E\mathbf V_E^\hT$. For any $\mathbf v\in\CC^{\dim E}$, the projection argument in the proof of Theorem~\ref{thm:structured-slope} gives
\begin{equation}
\min_{S\in\mathcal S_p}\|\mathbf P_S\mathbf v\|
=\operatorname{dist}(\mathbf v,\mathcal K_{\mathbf A}).
\label{eq:minimum-projection}
\end{equation}
For a unit receive direction $\mathbf b\in\CC^{m_{\rm rx}}$, the largest decrease in the in-phase component $\Re(\mathbf b^\hT\mathbf e)$ is $\rho\|\mathbf P_S\mathbf B^\hT\mathbf b\|$. Equation~\eqref{eq:minimum-projection} gives its minimum over $S$.

\begin{theorem}[Exact rate loss for retaining all auxiliary modes]
\label{thm:single-stream-recovery}
For $p>0$, $\rho>0$, and $r_\perp\le r_{\min}\le r_0$ in \eqref{eq:single-stream-rate}, $D_E^\star(r_{\min})\in\{p-1,p\}$. The following characterizations are equivalent.

\emph{(a) Receive space.} The largest effective field amplitude guaranteed for all commands with $p$ modes is
\begin{align}
a_p^\star(\rho)
&=\max_{S\in\mathcal S_p}
\min_{\substack{\mathbf w_E\in S\\\|\mathbf w_E\|\le\rho}}
\|\mathbf a+\mathbf B\mathbf w_E\|\nonumber\\
&=\max_{\|\mathbf b\|=1}
\bigl(\Re(\mathbf b^\hT\mathbf a)
-\rho\operatorname{dist}(\mathbf B^\hT\mathbf b,\mathcal K_{\mathbf A})\bigr)_+.
\label{eq:receive-support}
\end{align}
The minimum rate loss is
\begin{equation}
L_{p,E}^\star(\rho)=\log_2
\frac{1+\|\mathbf a\|^2}{1+[a_p^\star(\rho)]^2}.
\label{eq:geometric-loss}
\end{equation}

\emph{(b) Current space.} Put $\mathbf h=\mathbf B^\hT\mathbf a$. The rate floor allows a decrease of $\xi_s=2^{r_0-r_\perp}-2^{r_{\min}-r_\perp}$ in the squared field amplitude. We can retain all $p$ modes if and only if an ellipsoid centered at $\mathbf h$ intersects $\mathcal K_{\mathbf A}$, i.e., for some $\mu_s\in[0,\xi_s/\rho^2]$ and $\mathbf y\in\CC^{\dim E}$,
\begin{equation}
\mathbf h-\mathbf S_{\mu_s}^{1/2}\mathbf y\in\mathcal K_{\mathbf A},
\qquad \|\mathbf y\|\le1 ,
\label{eq:exact-single-stream}
\end{equation}
where $\mathbf S_{\mu_s}=(\xi_s-\mu_s\rho^2)(\mathbf B^\hT\mathbf B+\mu_s\Id)$. The smallest $r_0-r_{\min}$ satisfying \eqref{eq:exact-single-stream} equals \eqref{eq:geometric-loss}.
\end{theorem}
\begin{IEEEproof}
Let $\mathbf e_\star$ be the point of $\mathcal E_S$ closest to the origin. For any unit $\mathbf b$,
\[
\min_{\mathbf e\in\mathcal E_S}\Re(\mathbf b^\hT\mathbf e)
=\Re(\mathbf b^\hT\mathbf a)-\rho\|\mathbf P_S\mathbf B^\hT\mathbf b\|
\le\|\mathbf e_\star\|.
\]
If $\mathbf e_\star\ne\mathbf0$, minimizing the squared norm along the segment from $\mathbf e_\star$ to any $\mathbf e\in\mathcal E_S$ gives $\Re[\mathbf e_\star^\hT(\mathbf e-\mathbf e_\star)]\ge0$. Hence equality holds for $\mathbf b=\mathbf e_\star/\|\mathbf e_\star\|$. If the ellipsoid contains the origin, the positive part of the minimum is zero in every direction. Maximizing over $\mathbf b$ and $S$ in either order and applying \eqref{eq:minimum-projection} gives \eqref{eq:receive-support}. Substitution in \eqref{eq:single-stream-rate} gives \eqref{eq:geometric-loss}.

On $F\cap\mathbf h^\perp$, the cross term vanishes and $\|\mathbf a+\mathbf B\mathbf w_E\|^2=\|\mathbf a\|^2+\|\mathbf B\mathbf w_E\|^2$. As $\dim(F\cap\mathbf h^\perp)\ge p-1$, we can retain $p-1$ modes without rate loss. The Appendix derives \eqref{eq:exact-single-stream} from \eqref{eq:receive-support} for the remaining mode.
\end{IEEEproof}

At $r_{\min}=r_0$, \eqref{eq:exact-single-stream} requires $\mathbf h\in\mathcal K_{\mathbf A}$. Since $\mathbf g=2\mathbf h/[(1+\|\mathbf a\|^2)\ln 2]$ by \eqref{eq:single-stream-rate}, $g_p=0$ is equivalent to zero loss at any admissible radius.

Let $P=\rho^2$ denote the accepted power of the auxiliary current alone at full amplitude. At fixed gain threshold $t_A$, the required auxiliary response is $\eta_A=Pt_A$. Write $\xi_s^\star(P)=\|\mathbf a\|^2-[a_p^\star(\sqrt P)]^2$ and let $\mu_s^\star(P)$ be any S-lemma multiplier~\cite{polik2007} in \eqref{eq:exact-single-stream} at $\xi_s=\xi_s^\star(P)$.

\begin{corollary}[Power scaling of the received field loss]
\label{cor:power-scaling}
Under Theorem~\ref{thm:single-stream-recovery}, fix the reference link, $E$, and $t_A$. The decrease $\xi_s^\star$ in squared field amplitude is nondecreasing and concave in $P$. Wherever it is differentiable,
\begin{equation}
\frac{\mathrm d\xi_s^\star}{\mathrm dP}=\mu_s^\star,\qquad
\frac{\mathrm d L_{p,E}^\star(\sqrt P)}{\mathrm dP}
=\frac{\mu_s^\star}{(1+[a_p^\star(\sqrt P)]^2)\ln2}.
\label{eq:power-sensitivity}
\end{equation}
For $k>1$ and admissible powers $P>0$ and $kP$,
\begin{align}
\xi_s^\star(P)&\le\xi_s^\star(kP)\le\sqrt{k}\,\xi_s^\star(P),\nonumber\\
0&\le\sqrt{k}\,\mu_s^\star(kP)\le\mu_s^\star(P).
\label{eq:power-scaling}
\end{align}
Where $\xi_s^\star>0$ is differentiable, its local power-law exponent $\alpha_s=\mathrm d\ln\xi_s^\star/\mathrm d\ln P$ satisfies
\begin{equation}
\alpha_s(P)=\frac{P\mu_s^\star}{\xi_s^\star}
=\frac12\left(1-\frac{\|\mathbf B\mathbf w_E^\star\|^2}{\xi_s^\star}\right),
\;\;0\le\alpha_s<\tfrac12,
\label{eq:power-exponent}
\end{equation}
where $\mathbf w_E^\star$ is a worst command in an optimal subspace. With $\kappa=\operatorname{dist}(\mathbf h,\mathcal K_{\mathbf A})$, as $P\downarrow0$,
\[
\xi_s^\star(P)=2\kappa\sqrt P+O(P),\qquad
\mu_s^\star(P)=\kappa/\sqrt P+O(1).
\]
\end{corollary}

The proof is given in the Appendix. The multiplier $\mu_s^\star$ measures the decrease in squared field amplitude per additional watt. For $g_p>0$, $\kappa>0$ and $\alpha_s\to1/2$ as $P\downarrow0$. Quadrupling a small $P$ then nearly doubles $\xi_s^\star$ and halves $\mu_s^\star$. The rate loss need not follow this law since the remaining effective SNR also enters \eqref{eq:power-sensitivity}.

To bracket the loss in \eqref{eq:exact-single-stream}, we maximize each squared semiaxis $(\xi_s-\mu_s\rho^2)(b_i+\mu_s)$ over a multiplier interval, where $b_i$ are the eigenvalues of $\mathbf B^\hT\mathbf B$. A trust-region test~\cite{more1983} excludes the interval if the enclosing ellipsoid misses $\mathcal K_{\mathbf A}$.

\subsection{Minimum Current Overlap and Rate Loss}
\label{sec:finite-geometry}

\begin{corollary}[Rate-loss bound for minimum current overlap]
\label{cor:minimum-overlap}
For $\mathbf h=\mathbf B^\hT\mathbf a\ne\mathbf0$, let $\mathbf q=\mathbf h/\|\mathbf h\|$ and $\mathbf b_0=\mathbf a/\|\mathbf a\|$. The minimum squared overlap with the rate gradient is
\begin{equation}
\chi_{\min}(\mathbf q)=
\min_{S\in\mathcal S_p}\|\mathbf P_S\mathbf q\|^2
=\operatorname{dist}^2(\mathbf q,\mathcal K_{\mathbf A}).
\label{eq:minimum-overlap}
\end{equation}
Then
\begin{equation}
L_{p,E}^\star(\rho)\le
\log_2\frac{1+\|\mathbf a\|^2}
{1+\bigl(\|\mathbf a\|-\rho\|\mathbf B^\hT\mathbf b_0\|
\sqrt{\chi_{\min}(\mathbf q)}\bigr)_+^2}.
\label{eq:minimum-overlap-bound}
\end{equation}
Equality holds if and only if $\mathbf b_0$ attains the maximum in \eqref{eq:receive-support}. For $a_p^\star(\rho)>0$, this occurs precisely when an optimal subspace has $\mathbf e_\star=a_p^\star(\rho)\mathbf b_0$, where $\mathbf e_\star$ is the received field of minimum norm.
\end{corollary}
\begin{IEEEproof}
Apply \eqref{eq:minimum-projection} to $\mathbf q$ and set $\mathbf b=\mathbf b_0$ in \eqref{eq:receive-support}. For $a_p^\star(\rho)>0$, equality requires the supporting plane normal to $\mathbf b_0$ to touch an optimal ellipsoid at its nearest point, as in Theorem~\ref{thm:single-stream-recovery}. Conversely, such contact gives equality. If $a_p^\star(\rho)=0$, every admissible ellipsoid contains the origin.
\end{IEEEproof}

Since $\kappa=\|\mathbf h\|\sqrt{\chi_{\min}(\mathbf q)}$, both \eqref{eq:minimum-overlap-bound} and the exact loss have the first-order term $\rho g_p$ of Theorem~\ref{thm:structured-slope}. At finite amplitude, the nearest field can turn away from $\mathbf b_0$.

\subsection{Geometric Dependence of Mode Recovery}
\label{sec:trend}
\label{sec:principal-angles}

Let $E$ satisfy the power requirement of Section~\ref{sec:structured-rate}. In its coordinates, the receive operator is $\mathbf G_{C,E}=\mathbf G_C\mathbf Q_E$ and the auxiliary gain matrix is $\mathbf K_{A,E}=\mathbf Q_E^\hT\mathbf K_A\mathbf Q_E$. Consider a two-level spectrum $\mathbf K_{A,E}=\gamma_{\rm H}\mathbf P+\gamma_{\rm L}(\Id-\mathbf P)$, where $\mathbf P$ is an orthogonal projector and $0\le\gamma_{\rm L}<t_A\le\gamma_{\rm H}$. Let $F=\ran\mathbf P$ contain the $p=\dim F$ strong directions and $N=\ker\mathbf G_{C,E}$ be the receive null space. The principal angles $\alpha_j$ between $F$ and $N$ are indexed in increasing order. A unit current meets the gain threshold if and only if its angle to $F$ is at most $\phi=\arccos\sqrt{(t_A-\gamma_{\rm L})/(\gamma_{\rm H}-\gamma_{\rm L})}$.

\begin{theorem}[Principal-angle threshold]
\label{thm:principal-angle}
For $1\le d\le p$, the smallest possible projection norm $\|(\Id-\mathbf P_N)\mathbf V_E\|_2$ on a $d$-dimensional auxiliary subspace satisfying the gain threshold is
\begin{equation}
f_d(\phi)=
\begin{cases}
\sin((\alpha_d-\phi)_+), & d\le \dim N,\\
1, & d>\dim N,
\end{cases}
\label{eq:principal-angle-leak}
\end{equation}
where $\mathbf P_N$ is the orthogonal projector onto $N$. If the positive singular values of $\mathbf G_{C,E}$ are all $\gamma_C$, the minimum communication leakage gain is $\ell_d=\gamma_C f_d(\phi)$. Under exact response preservation, the count is $\#\{j:\alpha_j\le\phi\}$.
\end{theorem}
\begin{IEEEproof}
For a candidate with maximum angle $\psi<\pi/2$ to $N$, its projection into $N$ has dimension $d$. Each direction in the projected subspace has a preimage at angle at most $\psi$, and that preimage is at angle at most $\phi$ to $F$. The triangle inequality for angles between lines and the singular-value characterization of principal angles give $\alpha_d\le\psi+\phi$. For achievability, take the first $d$ principal pairs and rotate each $N$ direction toward its paired $F$ direction by $(\alpha_j-\phi)_+$. Their principal planes are orthogonal. The resulting subspace has maximum angle at most $\phi$ to $F$ and achieves \eqref{eq:principal-angle-leak}. When $d>\dim N$, any candidate contains a unit vector orthogonal to $N$, and choosing a subspace of $F$ meets the gain requirement.
\end{IEEEproof}

For a general spectrum, let $\mathbf P$ project onto the eigenvectors with gains at or above $t_A$. Replacing the gains on each side of the threshold by their respective maxima gives an upper two-level matrix with angle allowance $\phi_+$. The respective minima give a lower matrix with allowance $\phi_-$. For $1\le d\le\rank\mathbf P$, with both groups nonempty and $\mathbf G_{C,E}$ of positive rank, the minimum leakage gain $\ell_d=\min_{\mathbf V_E}\|\mathbf G_{C,E}\mathbf V_E\|_2$ among the auxiliary subspaces satisfies
\begin{equation}
\sigma_{\min,+}(\mathbf G_{C,E}) f_d(\phi_+)
\le \ell_d\le
\sigma_{\max}(\mathbf G_{C,E}) f_d(\phi_-).
\label{eq:principal-angle-sandwich}
\end{equation}
Here $\sigma_{\min,+}$ and $\sigma_{\max}$ are the smallest positive and largest singular values. The upper gain matrix admits every feasible subspace and thus gives the lower bound on leakage. The lower matrix yields a feasible subspace by the principal-plane construction. For $d\le\dim N$, $\alpha_d\le\phi_-$ guarantees zero leakage, whereas $\alpha_d>\phi_+$ requires positive leakage. For a scalar link, the largest worst-case receive magnitude is $(|h_0|-\rho\ell_d)_+$, which determines the rate loss by \eqref{eq:scalar-tolerance}.

\section{Numerical Results and Discussion}
\label{sec:numerics}
\setlength{\textfloatsep}{5.5pt plus .6pt minus .5pt}
\setlength{\abovecaptionskip}{2.5pt}
\subsection{Geometric Trends in Normalized Current Models}

\begin{figure}[t]
\centering
\begin{minipage}[t]{.48\columnwidth}
\centering
\includegraphics[width=\linewidth]{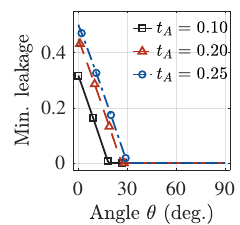}\\[-.55ex]
{\footnotesize (a)}
\end{minipage}\hfill
\begin{minipage}[t]{.48\columnwidth}
\centering
\includegraphics[width=\linewidth]{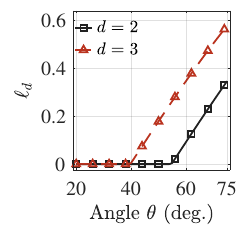}\\[-.55ex]
{\footnotesize (b)}
\end{minipage}
\caption{Mode recovery in the normalized current models. (a) Minimum receive projection cap for three auxiliary modes at three gain thresholds in the five-dimensional model. (b) Minimum leakage gain for two and three modes in the six-dimensional principal-angle model.}
\label{fig:subspace-trend}
\end{figure}

We first consider a five-dimensional current space with $\mathbf K_A=\diag(1,0.55,0.30,0,0)$ and a scalar receive row $\mathbf q_C^\hT$, where $\mathbf q_C=\cos\theta\,\mathbf e_1+\sin\theta\,\mathbf e_5$. Here $\mathbf e_j$ is the $j$th coordinate vector and $0^\circ\le\theta\le90^\circ$. The receive direction rotates from the strongest auxiliary direction toward the auxiliary null space as $\theta$ increases. For a minimum-power reference and $\rho^2\le P_{\max}-P_0$, the response and power constraints together impose a cap $a$ on $\|\mathbf V^\hT\mathbf q_C\|$.

For $0<t_A<0.30$, the second and third coordinate directions meet the auxiliary threshold and are orthogonal to $\mathbf q_C$. Any three-dimensional candidate contains a unit vector orthogonal to both directions. Its first-coordinate magnitude must be at least $\sqrt{t_A}$, so its projection magnitude onto $\mathbf q_C$ is at least
\begin{equation}
a_{\min}(\theta,t_A)
=\left(\sqrt{t_A}\cos\theta-\sqrt{1-t_A}\sin\theta\right)_+ .
\label{eq:trend-cap}
\end{equation}
The bound is attained by adding $\sin\psi\,\mathbf e_1-\cos\psi\,\mathbf e_5$ to the span of $\mathbf e_2$ and $\mathbf e_3$, where $\psi=\max\{\theta,\arcsin\sqrt{t_A}\}$. The count is two for $a<a_{\min}$ and three for $a\ge a_{\min}$. With exact response preservation, $a=0$ and the third mode becomes available at $\theta=\arcsin\sqrt{t_A}$. Thus a higher gain threshold requires a larger rotation away from $\mathbf e_1$, as shown in Fig.~\ref{fig:subspace-trend}(a).

Fig.~\ref{fig:subspace-trend}(b) illustrates the recovery of two and three modes in a six-dimensional space with three orthogonal principal planes. We set $\gamma_{\rm H}=1$, $\gamma_{\rm L}=0.04$, and $t_A=0.36$, giving $\phi=54.74^\circ$. The receive operator has unit singular values on $N^\perp$, and the principal angles are $15^\circ$, $\theta$, and $\theta+15^\circ$, with $20^\circ\le\theta\le75^\circ$. The third mode requires positive leakage once its principal angle exceeds $\phi$ at $\theta=39.74^\circ$. The second remains available under exact response preservation up to $54.74^\circ$.

\subsection{Feed and Load Models}
\label{sec:hardware}

For a structure with $m_p$ ports, $\mathbf i_p\in\CC^{m_p}$ contains the port currents, taken as positive into the structure, and $\mathbf Z_{\rm em}\in\CC^{m_p\times m_p}$ is the impedance matrix in the prescribed environment. If $\mathbf B_p\in\CC^{n\times m_p}$ maps port currents to current coefficients, define
\begin{equation}
\mathbf F_\nu=\mathbf H_\nu\mathbf B_p,\qquad
\mathbf R_{\rm em}=\Herm(\mathbf Z_{\rm em}).
\label{eq:port-data}
\end{equation}
Each column of $\mathbf F_\nu$ gives the response to a unit current at the corresponding port with the other port currents set to zero. The network model retains mutual coupling~\cite{wallace2004}.

For independent terminal-current control, $\mathbf i_p$ is the control vector in \eqref{eq:channel} and \eqref{eq:metric}, with response $\mathbf F_\nu$ and power matrix $\mathbf R_{\rm em}$. Single-RF-chain parasitic arrays use load-dependent radiation patterns~\cite{kalis2008,barousis2011,alrabadi2012}.

In the single-feed configuration, we drive port $1$ at a fixed terminal voltage $v_1$ and terminate the remaining ports in tunable passive loads. Let $\mathcal Q_{\rm load}\subseteq\RR^{n_q}$ be the admissible set for the real tuning vector $\mathbf q$. For each parasitic port $m=2,\ldots,m_p$, $z_m(\mathbf q)$ is its load impedance and $\Re z_m(\mathbf q)\ge0$. With $\mathbf e_{p,1}$ the first port-coordinate vector, the loaded network is
\begin{align}
\mathbf Z(\mathbf q)\mathbf i_p(\mathbf q)
 &=v_1\mathbf e_{p,1},\qquad
   \mathbf Z(\mathbf q)=\mathbf Z_{\rm em}+\mathbf Z_L(\mathbf q),\nonumber\\
\mathbf Z_L(\mathbf q)
 &=\diag\bigl(0,z_2(\mathbf q),\ldots,z_{m_p}(\mathbf q)\bigr).
\label{eq:single}
\end{align}
For the purely reactive loads used here, the accepted power is $P_{\rm acc}=\Re\{v_1^*i_{p,1}\}=\mathbf i_p^\hT\mathbf R_{\rm em}\mathbf i_p$, where $v_1^*$ is the complex conjugate of $v_1$ and $i_{p,1}$ is the current into the driven port.

For local analysis, fix a load state $\mathbf q_0$ with nonsingular $\mathbf Z(\mathbf q_0)$ and let $\mathbf i_p^0=\mathbf i_p(\mathbf q_0)$. The complex current Jacobian $\mathbf J_i\in\CC^{m_p\times n_q}$ and the real response Jacobians $\mathbf J_\nu\in\RR^{2m_\nu\times n_q}$ are
\begin{align}
(\mathbf J_i)_{:,k}
 &=-\mathbf Z(\mathbf q_0)^{-1}
        (\partial_{q_k}\mathbf Z_L)(\mathbf q_0)\,\mathbf i_p^0,\nonumber\\
\mathbf J_\nu
 &=\begin{bmatrix}
 \Re(\mathbf F_\nu\mathbf J_i)\\
 \Im(\mathbf F_\nu\mathbf J_i)
 \end{bmatrix}.
\label{eq:jacobian}
\end{align}
Let the columns of $\mathbf N_q$ form a real orthonormal basis for the subspace of tuning directions $\Delta\mathbf q$ that are feasible to first order for both signs and satisfy $\mathbf J_C\Delta\mathbf q=0$. The real rank $\rank_{\RR}(\mathbf J_A\mathbf N_q)$ counts the locally independent auxiliary responses.

We use the real reference metric $\mathbf M_q=\Re(\mathbf J_i^\hT\mathbf R_{\rm em}\mathbf J_i)$, assumed positive definite on the retained directions. The local gains are the values $\gamma$ for which $\mathbf N_q^\tT(\mathbf J_A^\tT\mathbf J_A-\gamma\mathbf M_q)\mathbf N_q\mathbf u=\mathbf 0$ for some $\mathbf u\ne\mathbf 0$.
The tuning parameters are real, so one complex current dimension corresponds to two real dimensions in comparisons with the independently driven case.

\subsection{Sheet and Receiver}

\begin{figure}[t]
\centering
\includegraphics[width=.57\columnwidth]{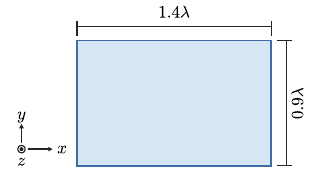}
\caption{Top view of the uniform resistive sheet used for distributed current control. The positive \(z\)-axis points out of the page.}
\label{fig:study-geometry}
\end{figure}

The resistive sheet in Fig.~\ref{fig:study-geometry} measures \(1.4\lambda\times0.9\lambda\), where \(\lambda\) is the free-space wavelength at \(3\) GHz. The distributed-current model uses a uniform surface resistance \(R_s=5\,\Omega/\square\). The auxiliary output includes both far-field polarizations within a cone of half-angle \(25^\circ\) centered on \(+z\). Thus \(\|\mathbf H_A\Delta\mathbf i\|^2\) is the cone power radiated by the auxiliary current alone. A unit-gain receiver observes the \(y\)-polarized field at \(100\lambda\) in the \(xz\) plane at an angle \(\theta_C\) measured from \(+z\). The complex receive coefficient is \(h=\sqrt{A_{\rm e}/Z_{\rm fs}}\,E_y\), where \(E_y\) is the RMS field, \(A_{\rm e}=\lambda^2/(4\pi)\) is the effective area, and \(Z_{\rm fs}\) is the free-space wave impedance~\cite{balanis2016}.

We discretize the electric field integral equation by the method of moments with Rao--Wilton--Glisson (RWG) basis functions~\cite{harrington1993,rao1982}. For distributed control, the RWG coefficients can vary independently. The accepted-power matrix combines the full-sphere radiation operator with the RWG mass matrix weighted by \(R_s\). The solver uses peak phasors, so its quadratic power expressions include a factor of \(1/2\) relative to the RMS convention in Section~\ref{sec:system}. Unless otherwise specified, we use \(P_0=0.4\) W and \(P_{\max}=1\) W. At full command amplitude, the accepted power of the auxiliary current alone is \(\rho^2=0.25\) W, so the threshold \(\eta_A=10\) mW gives \(t_A=0.04\). The default noise power corresponds to a \(15\)-dB signal-to-noise ratio (SNR) for the broadside minimum-power reference on the 533-unknown mesh.

\subsection{Sheet Gain Spectrum and the Reference Power Term}

\begin{figure}[t]
\centering
\begin{minipage}[t]{.48\columnwidth}
\centering
\includegraphics[width=\linewidth]{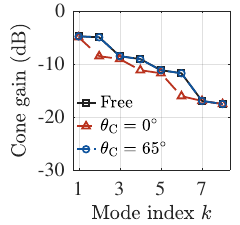}\\[-.55ex]
{\footnotesize (a)}
\end{minipage}\hfill
\begin{minipage}[t]{.48\columnwidth}
\centering
\includegraphics[width=\linewidth]{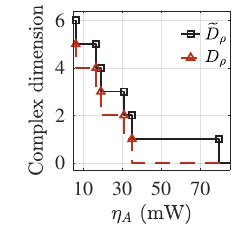}\\[-.55ex]
{\footnotesize (b)}
\end{minipage}
\caption{Sheet with 533 unknowns. (a) Cone gains for free currents and for a fixed receive coefficient at broadside or \(65^\circ\). (b) Mode count for the modified broadside reference under the power tests of Corollary~\ref{cor:penalty}.}
\label{fig:aperture-benchmark}
\end{figure}

In Fig.~\ref{fig:aperture-benchmark}(a), the observation cone is fixed. With the receiver outside the cone at \(65^\circ\), the first six gains remain close to those of the free current space. The broadside receive constraint lowers the sixth gain below \(t_A=0.04\), so exact response preservation leaves six modes at \(65^\circ\) and five at broadside. These counts agree on meshes with 147, 268, and 533 RWG coefficients. The broadside rate loss required to recover the sixth mode is more sensitive to mesh refinement, decreasing from about \(0.29\) to \(0.24\) bit/s/Hz across these meshes.

To isolate the coherent power term in \eqref{eq:worst-power}, we add \(0.15\) W in the leading auxiliary mode to the \(0.4\)-W broadside reference. The receive coefficient is unchanged because the added current lies in the receive null space. With \(P_0=0.55\) W, \(\rho^2=0.25\) W, and \(P_{\max}=0.80\) W, the total-power test requires the commands to be orthogonal to the modified reference. Within the receive null space this excludes the leading auxiliary mode. In Fig.~\ref{fig:aperture-benchmark}(b), the total-power count \(D_\rho\) is one below the separate-power count \(\widetilde D_\rho\) wherever the latter is positive. For \(\rho^2\gamma_2<\eta_A\le\rho^2\gamma_1\), where \(\gamma_k\) are the broadside gains in Fig.~\ref{fig:aperture-benchmark}(a), the count decreases from one to zero. The excluded mode would require \(1.187\) W when its current adds in phase with the reference.

\subsection{Peak Auxiliary Power and Mode Count}
\label{sec:peak-power}

\begin{figure}[t]
\centering
\begin{minipage}[t]{.48\columnwidth}
\centering
\includegraphics[width=\linewidth]{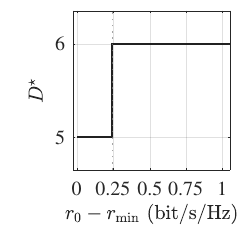}\\[-.55ex]
{\footnotesize (a)}
\end{minipage}\hfill
\begin{minipage}[t]{.48\columnwidth}
\centering
\includegraphics[width=\linewidth]{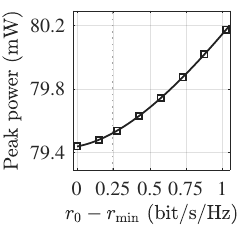}\\[-.55ex]
{\footnotesize (b)}
\end{minipage}
\caption{(a) Rate-constrained dimension \(D^\star\) and (b) peak auxiliary power versus permitted rate loss with both the receiver and the observation cone at broadside. The vertical dotted line marks the recovery of the sixth complex mode at the \(10\)-mW threshold.}
\label{fig:rate-count-and-peak}
\end{figure}

To compare peak cone power with the number of usable modes, we impose the same communication and accepted-power limits in both calculations. For the peak, we take \(\Delta\mathbf x=\mathbf v z\) with \(\|\mathbf v\|=1\) and enforce both limits for every \(|z|\le\rho\). Let \(\mathbf q_C=\mathbf g_C^{\hT}/\|\mathbf g_C\|\) and use the minimum-power reference \(\mathbf x_0=\sqrt{P_0}\mathbf q_C\) with \(P_0>0\) and \(P_0+\rho^2\le P_{\max}\). The disk radius \(\delta_C\) from \eqref{eq:scalar-tolerance} and the power test in \eqref{eq:worst-power} both restrict \(|\mathbf q_C^\hT\mathbf v|\). The peak power for one mode is
\begin{align}
P^{(1)}_{A,\mathrm{pk}}
 &=\rho^2 \max_{\substack{\|\mathbf v\|=1\\
                      |\mathbf q_C^\hT\mathbf v|\le a}}
    \mathbf v^\hT\mathbf K_A\mathbf v,\nonumber\\
a&=\min\left\{1,\frac{\delta_C}{\rho\|\mathbf g_C\|},
                     \frac{b_0}{\sqrt{P_0}}\right\}.
\label{eq:peak-aux-power}
\end{align}
At \(a=0\), \(P^{(1)}_{A,\mathrm{pk}}=\rho^2\gamma_1\). If a leading eigenvector of \(\mathbf K_A\) is feasible, \(P^{(1)}_{A,\mathrm{pk}}=\rho^2\lambda_1(\mathbf K_A)\). Otherwise, the cap \(|\mathbf q_C^\hT\mathbf v|=a\) is active, since any interior local maximum of the Rayleigh quotient attains the largest eigenvalue. Choose the phase of \(\mathbf v\) so that \(\mathbf v=a\mathbf q_C+\sqrt{1-a^2}\mathbf u\), with \(\|\mathbf u\|=1\) and \(\mathbf u\perp\mathbf q_C\). Let \(\mathbf K_{A,\perp}\) denote the operator \((\Id-\mathbf q_C\mathbf q_C^\hT)\mathbf K_A\) on \(\mathbf q_C^\perp\), and set \(\mathbf c=a(\Id-\mathbf q_C\mathbf q_C^\hT)\mathbf K_A\mathbf q_C/\sqrt{1-a^2}\). Up to a constant and a positive scale, the objective is \(F(\mathbf u)=\mathbf u^\hT\mathbf K_{A,\perp}\mathbf u+2\Re(\mathbf c^\hT\mathbf u)\). We solve \((\mu\Id-\mathbf K_{A,\perp})\mathbf u=\mathbf c\) with \(\mu\Id-\mathbf K_{A,\perp}\succeq0\) and \(\|\mathbf u\|=1\). For each unit vector \(\mathbf w\in\mathbf q_C^\perp\),
\[
F(\mathbf u)-F(\mathbf w)
=(\mathbf w-\mathbf u)^\hT
(\mu\Id-\mathbf K_{A,\perp})(\mathbf w-\mathbf u)\ge0 .
\]

Fig.~\ref{fig:rate-count-and-peak} shows the effect of lowering the rate floor at a fixed reference with \(P_0=0.4\) W, \(P_{\max}=1\) W, and \(\rho^2=0.25\)~W. On the 533-unknown mesh, exact response preservation gives five modes above the threshold. At a rate loss of \(0.241\) bit/s/Hz, the weakest combination in a six-dimensional subspace reaches \(10\) mW, increasing the count in Fig.~\ref{fig:rate-count-and-peak}(a). The largest gain changes little. From exact preservation to this transition, the peak in Fig.~\ref{fig:rate-count-and-peak}(b) rises by less than \(0.09\) mW on each of the three meshes tested.
\begin{figure}[t]
\centering
\begin{minipage}[t]{.48\columnwidth}
\centering
\includegraphics[width=\linewidth]{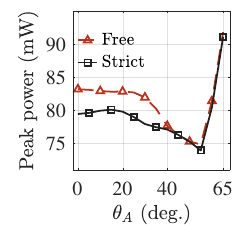}\\[-.55ex]
{\footnotesize (a)}
\end{minipage}\hfill
\begin{minipage}[t]{.48\columnwidth}
\centering
\includegraphics[width=\linewidth]{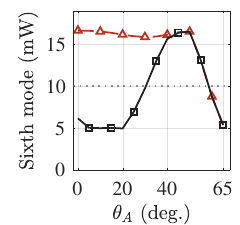}\\[-.55ex]
{\footnotesize (b)}
\end{minipage}
\caption{(a) Peak power and (b) sixth-mode power in a \(25^\circ\) cone rotated in the \(xz\) plane. Both cases use \(\rho^2=0.25\)~W. Only the strict case fixes the broadside receive coefficient. The dotted line marks \(10\) mW.}
\label{fig:auxiliary-cone-peak}
\end{figure}

With the broadside receive coefficient held fixed, we rotate the observation cone in the \(xz\) plane. Fig.~\ref{fig:auxiliary-cone-peak} shows the results for cone angles \(\theta_A\) from \(0^\circ\) to \(65^\circ\), measured from \(+z\) in \(5^\circ\) steps. The peak power decreases between \(35^\circ\) and \(55^\circ\) and then rises above its value at \(35^\circ\). Over the last \(10^\circ\), the sixth-mode power falls below the threshold and the count drops from six to five. At \(65^\circ\), the sixth-mode gains with and without receive protection are nearly equal, indicating that coupling to the cone limits this mode. Both additional meshes give the same counts at the angles checked.

\subsection{Auxiliary Power With a Minimum Communication Rate}

\begin{figure}[t]
\centering
\begin{minipage}[t]{.48\columnwidth}
\centering
\includegraphics[width=\linewidth]{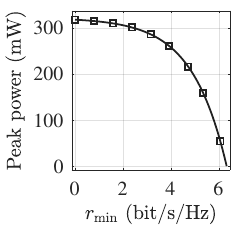}\\[-.55ex]
{\footnotesize (a)}
\end{minipage}\hfill
\begin{minipage}[t]{.48\columnwidth}
\centering
\includegraphics[width=\linewidth]{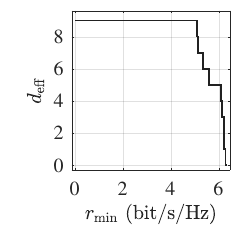}\\[-.55ex]
{\footnotesize (b)}
\end{minipage}
\caption{Sheet with a broadside receiver and a minimum-power reference at each communication rate. (a) Peak cone power from the auxiliary current. (b) Effective complex dimension. The budget is \(1\) W and the auxiliary threshold is \(10\) mW.}
\label{fig:sheet-residual-budget}
\end{figure}

When the communication link needs only a prescribed minimum rate, we choose a new minimum-power reference for each \(r_{\min}\). The auxiliary current preserves its receive coefficient and can use the entire remaining budget \(P_{\rm rem}(r_{\min})\) in \eqref{eq:rate-residual-budget}. The receiver and \(25^\circ\) cone are at broadside as before, with the same noise power, \(1\)-W budget, and \(10\)-mW auxiliary threshold.

Increasing the rate floor from \(3.15\) to \(5.03\) bit/s/Hz raises the communication power from \(0.10\) to \(0.40\) W. Although the peak in Fig.~\ref{fig:sheet-residual-budget}(a) decreases from \(286\) to \(191\) mW, all nine modes in Fig.~\ref{fig:sheet-residual-budget}(b) remain available over this range. At higher rates, the peak decreases more rapidly because the communication power grows with \(2^{r_{\min}}-1\). Each mode crosses the \(10\)-mW threshold at a different remaining power according to its gain.

\subsection{Single-Feed Reactive Tuning of the Resistive Sheet}

\begin{figure}[!t]
\centering
\begin{minipage}[t]{.48\columnwidth}
\centering
\includegraphics[height=.94\linewidth]{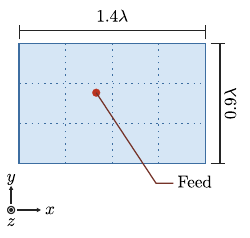}\\[-.55ex]
(a)
\end{minipage}\hfill
\begin{minipage}[t]{.48\columnwidth}
\centering
\includegraphics[height=.94\linewidth]{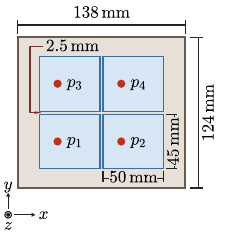}\\[-.55ex]
(b)
\end{minipage}
\caption{Top views of the feed configurations. (a) Resistive sheet with the localized feed and \(4\times3\) reactance partition. (b) Common-ground \(2\times2\) patch array with discrete ports \(p_1\)--\(p_4\).}
\label{fig:fed-study-geometry}
\end{figure}

The same aperture is excited by a single fixed voltage \(v_f\) multiplying a localized impressed tangential field. The field is \(y\)-polarized with a Gaussian envelope of standard deviation \(0.065\lambda\) centered at \((x,y)=(-0.12,0.08)\lambda\). We divide the sheet into \(2\times3\) or \(4\times3\) equal rectangular regions, with the latter partition shown in Fig.~\ref{fig:fed-study-geometry}(a). In each region \(S_k\), the surface impedance is \(R_s+jq_k\), with the uniform resistance \(R_s\) and an independently adjustable reactance \(q_k\in[-50,50]\,\Omega/\square\). With \(\mathbf G_k\) denoting the RWG mass matrix of \(S_k\), the current satisfies
\begin{equation}
\left(\mathbf Z_{\rm s,0}+
 j\sum_k q_k\mathbf G_k\right)\mathbf i(\mathbf q)
=v_f\mathbf f .
\label{eq:sheet-system}
\end{equation}
Here the matrix in parentheses is \(\mathbf Z_{\rm s}(\mathbf q)\), with \(\mathbf Z_{\rm s}(\mathbf 0)=\mathbf Z_{\rm s,0}\). The vector \(\mathbf f\) is the RWG testing vector of the impressed field per unit voltage. The voltage \(v_f\) is fixed to give \(P_0=0.4\) W at \(\mathbf q=\mathbf 0\). The reactive controls leave \(\mathbf R\) independent of \(\mathbf q\), giving \(P_{\rm acc}(\mathbf q)=\mathbf i(\mathbf q)^{\hT}\mathbf R\mathbf i(\mathbf q)\). Applying \eqref{eq:jacobian} with \(\partial_{q_k}\mathbf Z_{\rm s}=j\mathbf G_k\) and output maps \(\mathbf H_\nu\) gives the local gains, expressed as cone power per watt of the linearized current change.

Increasing the number of regions from six to twelve raises the local auxiliary rank from four to ten. At \(t_A=0.04\), only one real mode meets the threshold for six regions at either receiver angle on the finest mesh. With twelve regions, the count increases to two at broadside and four at \(65^\circ\) on all three conforming meshes with 303, 548, and 865 unknowns. The relaxed current space supports five and six complex modes at the same two angles. On the three meshes, the analytical Jacobian agrees with centered finite differences to within \(4.7\times10^{-9}\) in relative norm. On the finest mesh, the accepted-power matrices computed from the impedance and from far-field flux plus sheet loss differ by \(1.1\times10^{-6}\) in relative Frobenius norm.

\begin{figure}[t]
\centering
\begin{minipage}[t]{.48\columnwidth}
\centering
\includegraphics[width=\linewidth]{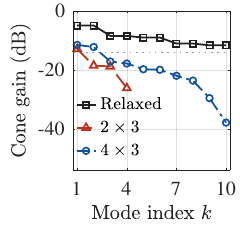}\\[-.55ex]
{\footnotesize (a)}
\end{minipage}\hfill
\begin{minipage}[t]{.48\columnwidth}
\centering
\includegraphics[width=\linewidth]{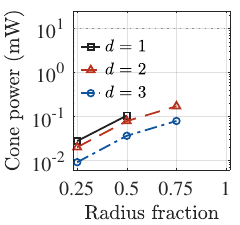}\\[-.55ex]
{\footnotesize (b)}
\end{minipage}
\caption{Single-feed sheet at broadside. (a) Local gains for a fixed receive coefficient, with the relaxed spectrum in real dimensions. (b) Minimum sampled cone power in \(d\) dimensions. Markers require all sampled commands to meet the communication, reactance, and power constraints. Dotted lines indicate the thresholds.}
\label{fig:single-feed-study}
\end{figure}

At \(\mathbf q=\mathbf 0\), we map the \(d\) leading right singular vectors of \(\mathbf J_A\mathbf N_q\) back through the orthonormal null-space basis \(\mathbf N_q\) to form \(\mathbf B_d\). A trial command \(\mathbf q=\mathbf B_d\mathbf u\), \(\mathbf u\in\RR^d\), gives the linearized current change \(\mathbf J_i\mathbf B_d\mathbf u\). With \(\mathbf M_q=\Re(\mathbf J_i^\hT\mathbf R\mathbf J_i)\), the largest linearized trial radius is
\begin{equation}
\rho_q=\min\!\left\{
  \frac{q_{\rm lim}}{\max_k\|(\mathbf B_d)_{k,:}\|},
  \frac{\rho}{\sqrt{\lambda_1(\mathbf B_d^\tT\mathbf M_q\mathbf B_d)}}
  \right\},
\label{eq:trial-radius}
\end{equation}
where \((\mathbf B_d)_{k,:}\) is row \(k\). The two terms enforce the reactance bound \(q_{\rm lim}=50\,\Omega/\square\) and the auxiliary-current power limit \(\rho^2=0.25\) W for every \(\|\mathbf u\|\le\rho_q\) in the linearization.

For twelve controls, we sample \(0.25\), \(0.5\), \(0.75\), and \(1\) times \(\rho_q\). At each radius, we use both signs for \(d=1\), 32 equally spaced directions for \(d=2\), and the six signed axes and 28 pseudorandom directions for \(d=3\). Damped Newton steps in the row space of \(\mathbf J_C\) target the reference receive coefficient. We check the full-wave solution against the \(10^{-8}\) relative receive tolerance, reactance and auxiliary-current limits, and the \(1\)-W total accepted-power limit.

Of the 272 commands tested for each angle, 251 are feasible at broadside and 198 at \(65^\circ\). The largest cone powers among the feasible states are \(0.519\) and \(1.164\) mW, respectively, below the \(10\)-mW threshold in both cases. The local gains in Fig.~\ref{fig:single-feed-study}(a) are normalized per watt. The finite tests in Fig.~\ref{fig:single-feed-study}(b) also restrict the current change attainable within the reactance range and give no guarantee between samples.
Comparing the gain spectra with and without receive protection and checking the finite commands helps distinguish limitations due to cone coupling, the receiver constraint, and the available tuning range.

\subsection{Closely Spaced Patch Array With Discrete Ports}
We use the closely spaced array in Fig.~\ref{fig:fed-study-geometry}(b) to study auxiliary control with coupled discrete feeds. The array consists of four \(50\times45\) mm perfectly conducting patches, \(3.2\) mm above a common \(138\times124\) mm ground plane. The gap between adjacent patch edges is \(2.5\) mm, or \(0.023\lambda\) at \(2.8\) GHz. Each feed is represented by a \(1.2\)-mm-wide vertical strip from the ground to the patch. The discrete port applies a voltage across the transverse RWG edge halfway up the strip, and the terminal current is the RWG coefficient multiplied by the edge length. The unit-gain receiver at \(100\lambda\) observes the in-plane transverse polarization in the \(xz\) cut.

The mutual impedances describe coupling between the patch feeds~\cite{pozar1982}. With \(50\)-\(\Omega\) real reference impedances~\cite{kurokawa1965}, the coupling \(20\log_{10}|S_{21}|\) from \(p_1\) to \(p_2\) is \(-7.23\) and \(-5.43\) dB on the 1152- and 1720-unknown meshes, respectively. Both meshes show stronger coupling along the \(x\)-directed patch pair.

With all four ports driven independently, four real auxiliary modes meet \(t_A=0.04\) at the minimum-power reference for each receiver direction and mesh. With only \(p_1\) driven and \(p_2\)--\(p_4\) loaded by reactances in \([-50,50]\,\Omega\), preserving the receive coefficient leaves one real local mode. At each amplitude for which both signs are feasible, we take the smaller of the two cone powers. Even the largest of these minima is below \(10\) mW on both meshes. As for the sheet in Fig.~\ref{fig:single-feed-study}, the finite trials illustrate how the available reactance range restricts the current change.

\subsection{Number and Placement of Driven Ports}

\begin{figure}[t]
\centering
\begin{minipage}[t]{.48\columnwidth}
\centering
\includegraphics[width=\linewidth]{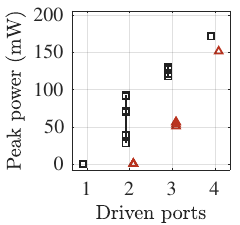}\\[-.55ex]
{\footnotesize (a)}
\end{minipage}\hfill
\begin{minipage}[t]{.48\columnwidth}
\centering
\includegraphics[width=\linewidth]{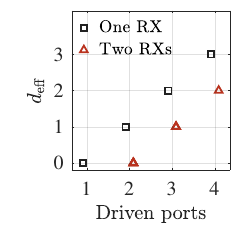}\\[-.55ex]
{\footnotesize (b)}
\end{minipage}
\caption{(a) Peak cone power and (b) mode count on the 1720-unknown mesh. Markers give the values for feasible feed subsets at \(3.10\) bit/s/Hz. Bars span their ranges. For two receivers, the curves start at two driven ports.}
\label{fig:patch-driven-port-count}
\end{figure}
To examine how the choice of feeds affects the available modes, we drive subsets of the same array and terminate the other ports in \(R_L=50\,\Omega\). Let \(\mathcal D\) and \(\mathcal L\) denote the driven and terminated ports, respectively. The terminal currents point into the array, so \(\mathbf v_{\mathcal L}=-R_L\mathbf i_{\mathcal L}\). From the four-port impedance relation, the induced currents are
\begin{equation}
\mathbf i_{\mathcal L}=-\bigl(\mathbf Z_{\mathcal L\mathcal L}+R_L\Id\bigr)^{-1}\mathbf Z_{\mathcal L\mathcal D}\mathbf i_{\mathcal D},
\label{eq:matched-port-currents}
\end{equation}
where the subscripts select rows and columns of \(\mathbf Z_{\rm em}\). The resulting input impedance normalizes accepted power at the driven terminals, including radiation and dissipation in the terminations. The currents on all four patches enter the field calculation.

On both meshes, we test all 15 nonempty feed subsets for a broadside receiver and for a common message at \((-45^\circ,45^\circ)\). Both cases use the default noise power, a \(3.10\)-bit/s/Hz floor, a \(1\)-W budget, and a \(10\)-mW threshold in the broadside cone. For two receivers, we minimize reference power over the relative phase and then along each magnitude boundary. With one drive, the weaker link sets the power. Once the resulting coefficients are fixed, the remaining power is available in the communication null space.

At broadside, the sheet in Fig.~\ref{fig:sheet-residual-budget}(b) supports nine modes at the same rate. The array count in Fig.~\ref{fig:patch-driven-port-count}(b) rises from zero to three as we increase the number of drives from one to four. With four drives, preserving the receive coefficient leaves three modes, all above threshold. Each two-port subset supports one mode. The \(x\)-directed pair \(p_1,p_2\) gives a higher peak than \(p_1,p_3\) because it leaves more power for auxiliary radiation and has a larger conditional gain.

For two receivers, the channel rows are independent for every subset with at least two driven ports. Preserving both coefficients therefore leaves no auxiliary mode with two driven ports and one mode with three. Driving all four ports gives two modes and a peak of \(150.8\) mW. Both meshes give the same counts for every subset with at least two drives.

\subsection{Rate Cost, Receiver Placement, and SNR}
\label{sec:rate-sweep}

\begin{figure}[t]
\centering
\begin{minipage}[t]{.48\columnwidth}
\centering
\includegraphics[width=\linewidth]{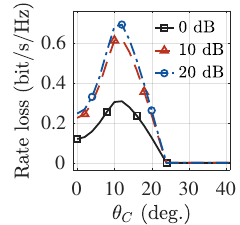}\\[-.55ex]
{\footnotesize (a)}
\end{minipage}\hfill
\begin{minipage}[t]{.48\columnwidth}
\centering
\includegraphics[width=\linewidth]{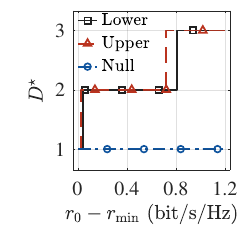}\\[-.55ex]
{\footnotesize (b)}
\end{minipage}
\caption{Mode recovery at \(t_A=0.04\). (a) Loss for the sixth sheet mode at three SNRs. (b) Bounds for the patch array at \((-45^\circ,45^\circ)\) with the default noise power and 1720 unknowns. The null space preserves both receive coefficients.}
\label{fig:comm-sweeps}
\end{figure}

On the sheet, the receiver angle changes the overlap of the channel with the auxiliary modes. The minimum-power reference is computed at each angle from \(0^\circ\) to \(80^\circ\) in \(2^\circ\) steps. With the default noise power, the largest sampled loss is \(0.672\) bit/s/Hz at \(12^\circ\), and the loss vanishes by \(24^\circ\). In Fig.~\ref{fig:comm-sweeps}(a), we adjust the noise at each angle. For the same fractional decrease in receive magnitude, \eqref{eq:scalar-tolerance} gives a higher loss at a higher reference SNR.

\subsection{Common-Message Rate With Two Receivers}
\label{sec:two-rx}

In Fig.~\ref{fig:comm-sweeps}(b), two receivers decode the same Gaussian stream from the array. For channel rows \(\mathbf g_k\) and noise powers \(\sigma_{n,k}^2\), we scale a minimum-power reference with equal receive magnitudes to \(P_0\). With \(m_k(\mathbf V)=(|\mathbf g_k\mathbf x_0|-\rho\|\mathbf g_k\mathbf V\|)_+\), the worst common rate is
\[
\min_{\|\mathbf z\|\le\rho}r(\mathbf x_0+\mathbf V\mathbf z)
=\min_{k=1,2}\log_2\!\left(1+\frac{m_k^2(\mathbf V)}{\sigma_{n,k}^2}\right).
\]
For equal noise powers, \eqref{eq:scalar-tolerance} gives the same disk radius \(\delta_C\) for both receivers at any positive rate floor.

For the two receivers, we extend the spectral bound in Theorem~\ref{thm:bounds} using nonnegative multipliers \(\beta_0,\beta_1,\beta_2\) for the power test and the two receive rows. For \(\mathbf M(\boldsymbol\beta)=\mathbf K_A-\beta_0\mathbf K_0-\sum_{k=1}^2\beta_k\mathbf g_k^\hT\mathbf g_k\), a necessary condition for \(d\) modes is
\begin{equation}
\frac{\delta_C^2}{\rho^2}\ge
\frac{t_A-\lambda_d(\mathbf M(\boldsymbol\beta))-\beta_0 b_0^2}
     {\beta_1+\beta_2},
\qquad \beta_1+\beta_2>0 .
\label{eq:two-rx-disk-threshold}
\end{equation}
We search numerically over the multipliers and test candidate subspaces for an upper bound [Fig.~\ref{fig:comm-sweeps}(b)]. At \(r_0=4\) and \(r_{\min}=3.10\) bit/s/Hz, both meshes give three modes for \((-45^\circ,45^\circ)\) and two for \((0^\circ,20^\circ)\) and \((0^\circ,65^\circ)\). On the finer mesh, the third mode costs \(0.719\)--\(0.805\) and \(1.011\)--\(1.067\) bit/s/Hz for the first two pairs, respectively. For the last pair, the required radius exceeds the reference magnitude, so no positive common rate allows a third mode.

\subsection{Mode Recovery in the Two-Stream Link}
\begin{figure}[t]
\centering
\begin{minipage}[t]{.48\columnwidth}
\centering
\includegraphics[width=\linewidth]{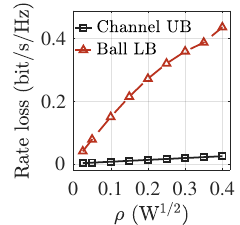}\\[-.55ex]
{\footnotesize (a)}
\end{minipage}\hfill
\begin{minipage}[t]{.48\columnwidth}
\centering
\includegraphics[width=\linewidth]{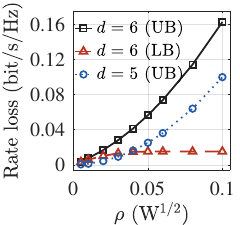}\\[-.55ex]
{\footnotesize (b)}
\end{minipage}
\caption{Rate-loss bounds on the 1720-unknown mesh for \((-45^\circ,45^\circ)\), \(c=0.5\), and \(t_A=0.04\). (a) Three modes with the weaker stream varied. The lower bound is for the Frobenius ball. (b) Five and six modes with both streams varied. UB and LB denote upper and lower bounds.}
\label{fig:structured-recovery}
\end{figure}

In the two-stream link, a single receiver processes the two branches jointly. A four-port precoder \(\mathbf X\in\CC^{4\times2}\) carries independent unit-variance Gaussian streams. With noise covariance \(\sigma_n^2\left[\begin{smallmatrix}1&c\\c&1\end{smallmatrix}\right]\), \(c=0\) or \(0.5\), we assign \(P_0/2\) to each right singular direction of the whitened channel \(\mathbf G_{\rm w}\) and set \(\sigma_n\) for \(r_0=4\) bit/s/Hz. The mean squared auxiliary response is \(\|\mathbf G_{A,\rm col}\Delta\mathbf X\|_F^2\). For \((-45^\circ,45^\circ)\), \(c=0.5\), and \(r_{\min}=3.15\) bit/s/Hz, \eqref{eq:joint-rate-guard} certifies four modes on both meshes, compared with two when each singular value is assigned the entire Frobenius radius.

Varying one stream gives one complex dimension per port, and three modes meet \(t_A=0.04\) in Fig.~\ref{fig:structured-recovery}(a). At \(\rho=0.4\,\mathrm W^{1/2}\), \(\eta_A=6.4\) mW and the maximum accepted power is \(0.9178\) W. On the finer mesh the second principal angle exceeds \(\phi_+\) in \eqref{eq:principal-angle-sandwich}, precluding two modes with both receive coefficients fixed.

Every three-dimensional subspace of \(E\) has a nonzero intersection with the two-dimensional space \(\ran(\mathbf G_{\rm w}^{\hT})\). Thus any enclosing ball has radius \(\delta_{\rm F}\ge\delta_{\rm lb}=\rho\sigma_2(\mathbf G_{\rm w})\). For each \(\sigma_i=\sigma_i(\mathbf H_0)\), this ball permits a change to \((\sigma_i-\delta_{\rm lb})_+\) with the other singular values unchanged up to reordering. Since \(r_{\rm ball}\) is nonincreasing,
\begin{align}
r_0-r_{\rm ball}(\delta_{\rm F})&\ge r_0-r_{\rm ball}(\delta_{\rm lb})\nonumber\\
&\ge\max_i \log_2
\frac{1+\sigma_i^2}{1+(\sigma_i-\delta_{\rm lb})_+^2}.
\label{eq:ball-loss-lb}
\end{align}

At \(\rho=0.4\,\mathrm W^{1/2}\) in Fig.~\ref{fig:structured-recovery}(a), we obtain \(0.02363<L_{3,E}^\star(\rho)<0.02366\) bit/s/Hz. The Frobenius ball also permits changes in the stream held fixed in \eqref{eq:single-stream-rate} and requires a loss of at least \(0.4361\) bit/s/Hz.

When both streams vary [Fig.~\ref{fig:structured-recovery}(b)], \(g_6>0\) in Theorem~\ref{thm:structured-slope} gives a linear loss for six modes at small radii. For five modes, a subspace orthogonal to the rate gradient gives a quadratic upper bound. At \(\rho=0.01\,\mathrm W^{1/2}\), the loss for six modes lies between \(0.0056\) and \(0.0073\) bit/s/Hz, and the cost of five modes is at most \(0.0010\) bit/s/Hz.

\subsection{Current Overlap and Rate Loss}
\begin{figure}[t]
\centering
\begin{minipage}[t]{.48\columnwidth}
\centering
\includegraphics[width=\linewidth]{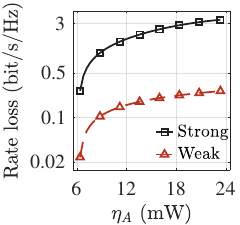}\\[-.55ex]
{\footnotesize (a)}
\end{minipage}\hfill
\begin{minipage}[t]{.48\columnwidth}
\centering
\includegraphics[width=\linewidth]{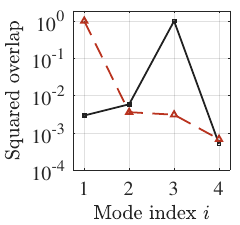}\\[-.55ex]
{\footnotesize (b)}
\end{minipage}
\caption{Array of Fig.~\ref{fig:structured-recovery} at \(\rho=0.4\,\mathrm W^{1/2}\). (a) Minimum rate loss for three modes versus the cone-power threshold. (b) Squared current overlaps with the auxiliary modes in order of decreasing cone gain.}
\label{fig:threshold-overlap}
\end{figure}

In Fig.~\ref{fig:threshold-overlap}(a), we increase \(\eta_A\) from \(6.4\) to \(23.37\) mW at \(P=0.16\) W. Three modes remain available, yet the loss rises from \(0.261\) to \(3.415\) bit/s/Hz for the stronger stream and from \(0.024\) to \(0.259\) bit/s/Hz for the weaker one. Both meshes give the same ordering.

Fig.~\ref{fig:threshold-overlap}(b) compares the unit reference currents \(\mathbf q_j\) with the eigenvectors \(\mathbf f_i\) of \(\mathbf K_{A,E}\) in order of decreasing cone gain \(\lambda_i\). The stronger stream has \(|\mathbf q_1^\hT\mathbf f_3|^2\simeq0.991\). The branch phase differences before whitening are \(-165.2^\circ\) for \(\mathbf f_3\) and \(-167.1^\circ\) for \(\mathbf q_1\). The weaker stream has an even larger overlap, \(|\mathbf q_2^\hT\mathbf f_1|^2\simeq0.993\). Why does varying this stream cost so little?

At \(0.16\) W, modes 1, 3, and 4 radiate \(78.08\), \(23.37\), and \(6.12\) mW into the cone. Every three-dimensional subspace of \(\CC^4\) intersects \(\operatorname{span}\{\mathbf f_i,\mathbf f_4\}\) for \(i=1,3\). A unit current in this intersection meets the gain requirement only if
\[
|\mathbf f_i^\hT\mathbf w_E|^2\ge
\frac{t_A-\lambda_4}{\lambda_i-\lambda_4}.
\]
At \(t_A=\lambda_3\simeq0.14606\), the bound is unity for \(i=3\), so every admissible subspace contains \(\mathbf f_3\). In phase opposition, this mode alone cancels \(89\%\) of the stronger stream's amplitude along its receive direction and costs \(3.410\) bit/s/Hz. For \(i=1\), the bound is only \(0.240\). The high gain of \(\mathbf f_1\) allows a large component along \(\mathbf f_4\), which has little overlap with either reference current. In the worst command for the weaker stream, \(\mathbf f_1\) accounts for \(23.6\%\) of the auxiliary current power but supplies \(79\%\) of the cone power.

For all combinations in \(S=\ran\mathbf V_E\), the relevant squared overlap is
\begin{equation}
\chi_j(S)=
\max_{\substack{\mathbf w_E\in S\\\|\mathbf w_E\|=1}}
|\mathbf q_j^\hT\mathbf w_E|^2
=\|\mathbf V_E^\hT\mathbf q_j\|^2 .
\label{eq:current-subspace-overlap}
\end{equation}
Vary stream \(j\) and hold stream \(k\) fixed. Write \(\Delta_\ell=\mathbf q_\ell^\hT\mathbf w_E/\sqrt{P_0/2}\) for the relative current components, \(\ell=1,2\). The columns of \(\mathbf H_0\) are orthogonal, with \(\sigma_\ell=\sigma_\ell(\mathbf H_0)\) and rate contributions \(r_{\ell,0}=\log_2(1+\sigma_\ell^2)\). In the left singular basis, \(\mathbf M^{-1/2}\) attenuates only the component along stream \(k\). Hence
\begin{align}
&r\bigl(\mathbf H_0+\mathcal C_E(\mathbf w_E)\bigr)=r_{k,0}\nonumber\\
&\quad+\log_2\!\left(1+\sigma_j^2|1+\Delta_j|^2+
\frac{\sigma_k^2|\Delta_k|^2}{1+\sigma_k^2}\right).
\label{eq:two-stream-components}
\end{align}
Since only \(\Delta_j\) enters to first order, the rate gradient points along \(\mathbf q_j\), and \(\mathbf B^\hT\mathbf b_0=\sigma_j\mathbf q_j/\sqrt{P_0/2}\). For squared overlap \(x\), let
\begin{equation}
U_j(x)=\log_2\frac{1+\sigma_j^2}
{1+\sigma_j^2\bigl(1-\rho\sqrt{2x/P_0}\bigr)_+^2}.
\label{eq:subspace-loss-bound}
\end{equation}
By Corollary~\ref{cor:minimum-overlap}, \(L_{3,E}^\star\le U_j(\chi_{\min}(\mathbf q_j))\le U_j(\chi_j(S))\le r_{j,0}\). For fixed \(S\) with nonzero projections, the largest cancellation occurs at \(\mathbf w_E=-\rho\mathbf P_S\mathbf q_j/\sqrt{\chi_j(S)}\), since \(\rho\sqrt{2\chi_j(S)/P_0}<1\). The last term of \eqref{eq:two-stream-components} vanishes for this command if and only if the projections of \(\mathbf q_j\) and \(\mathbf q_k\) onto \(S\) are orthogonal. Denote the principal angle between the projected directions by \(\vartheta\). Restricting the command to \(S\cap\mathbf q_k^\perp\) removes this term and reduces the squared overlap to \(\chi_j(S)\sin^2\vartheta\). The worst loss \(L_j(S,\rho)\) therefore satisfies
\begin{figure}[t]
\centering
\begin{minipage}[t]{.48\columnwidth}
\centering
\includegraphics[width=\linewidth]{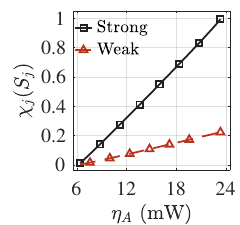}\\[-.55ex]
{\footnotesize (a)}
\end{minipage}\hfill
\begin{minipage}[t]{.48\columnwidth}
\centering
\includegraphics[width=\linewidth]{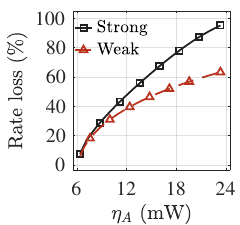}\\[-.55ex]
{\footnotesize (b)}
\end{minipage}
\caption{Same array and thresholds as in Fig.~\ref{fig:threshold-overlap}. (a) Squared overlap of the reference current with the selected three-dimensional auxiliary subspace. (b) Rate loss as a percentage of the reference rate contributed by the varied stream.}
\label{fig:subspace-overlap}
\end{figure}
\begin{equation}
U_j(\chi_j(S)\sin^2\vartheta)
\le L_j(S,\rho)\le U_j(\chi_j(S)).
\label{eq:projected-angle-loss}
\end{equation}
The bounds coincide at \(\vartheta=90^\circ\). In Fig.~\ref{fig:subspace-overlap}(a), \eqref{eq:exact-single-stream} selects \(S_j\) within \(2\times10^{-5}\) bit/s/Hz of the minimum. The overlaps rise from \(0.0112\) to \(0.9942\) and from \(0.0020\) to \(0.2221\) for the stronger and weaker streams. At \(23.37\) mW, \(\vartheta=86.5^\circ\) and \(85.8^\circ\), respectively. The worst commands cancel \(89.2\%\) and \(42.1\%\) of the reference amplitudes, within \(0.1\) percentage point of the largest possible cancellation.

For the weaker stream at \(6.4\) mW, \(\vartheta=56.9^\circ\). The worst command cancels only \(3.36\%\) of the amplitude, since canceling the full \(3.98\%\) would also produce a field along the stronger stream. Minimizing the overlap separately reduces the loss bound from \(0.02809\) to \(0.02377\) bit/s/Hz, close to the computed \(0.02365\) bit/s/Hz. In all 174 cases on the two meshes, the receive-space loss lay within the current-space bounds. The optimal receive normal was within \(3.1^\circ\) of \(\mathbf b_0\), and the minimum-overlap bound exceeded the lower bound by less than \(0.00052\) bit/s/Hz.

The streams carry equal power but contribute \(3.591\) and \(0.409\) bit/s/Hz to the reference rate. At the upper threshold the losses amount to \(95.1\%\) and \(63.2\%\) of these contributions [Fig.~\ref{fig:subspace-overlap}(b)]. Losing nearly two thirds of the weaker stream's rate thus costs only \(6.5\%\) of the total rate.

\subsection{Power Dependence of the Received Field Loss}
\begin{figure}[t]
\centering
\begin{minipage}[t]{.48\columnwidth}
\centering
\includegraphics[width=\linewidth]{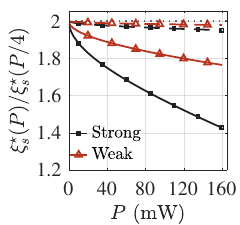}\\[-.55ex]
{\footnotesize (a)}
\end{minipage}\hfill
\begin{minipage}[t]{.48\columnwidth}
\centering
\includegraphics[width=\linewidth]{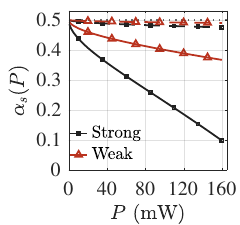}\\[-.55ex]
{\footnotesize (b)}
\end{minipage}
\caption{Power dependence for three modes on the array of Fig.~\ref{fig:subspace-overlap}. (a) Ratio of the decreases in squared field amplitude at \(P\) and \(P/4\). (b) Local power-law exponent. Dashed and solid curves give \(t_A=0.04\) and \(t_A=\lambda_3\), respectively. Dotted lines indicate the small-power limits.}
\label{fig:power-scaling}
\end{figure}

In Fig.~\ref{fig:power-scaling}, $P$ varies at fixed $t_A$. For each stream and power, we select the three-dimensional subspace by \eqref{eq:receive-support}. At \(t_A=0.04\), increasing \(P\) from \(40\) to \(160\) mW increases the loss in squared field amplitude by factors of \(1.95\) and \(1.98\) for the stronger and weaker streams, respectively. Over the same interval, \(\mu_s^\star\) falls to \(47.5\%\) and \(49.0\%\) of its initial value. At \(t_A=\lambda_3\), the loss ratios fall to \(1.43\) and \(1.76\), and the corresponding slopes fall to \(9.8\%\) and \(36.7\%\) of their initial values.

Since the two fields add coherently at the receiver, expanding the squared amplitude gives
\[
\xi_s^\star=-2\Re(\mathbf a^\hT\mathbf B\mathbf w_E^\star)
             -\|\mathbf B\mathbf w_E^\star\|^2 .
\]
At small powers the cross term due to destructive interference is of order \(\sqrt P\). The squared amplitude of the auxiliary field offsets part of this decrease and is at most \(P\|\mathbf B\|_2^2\). At the lower threshold, the small current overlaps in Fig.~\ref{fig:subspace-overlap}(a) limit the cancellation, and the loss varies nearly as \(\sqrt P\). At the upper threshold, every admissible subspace contains \(\mathbf f_3\), allowing the auxiliary field to nearly cancel the stronger stream. At~\(160\)~mW,~the squared auxiliary field amplitude amounts to \(80.5\%\) of the net decrease for this stream and \(26.7\%\) for the weaker one. Equation~\eqref{eq:power-exponent} gives the corresponding exponents of \(0.098\) and \(0.367\) in Fig.~\ref{fig:power-scaling}(b). As the effective SNR falls, the rate becomes more sensitive to a further decrease in squared amplitude [\eqref{eq:power-sensitivity}]. The stronger stream's rate loss thus more than doubles, from \(1.456\) to \(3.415\) bit/s/Hz.

\section{Conclusion}
\label{sec:conclusion}

\looseness=1\relax This paper examined the number and strength of independently controllable auxiliary electromagnetic responses under communication and accepted-power constraints. At a fixed communication response, the conditional singular values and remaining power determine the reachable ellipsoid, whereas spectral bounds delimit the dimension at finite tolerance. For affine MIMO links, the reference channel bounds the dimension lost to a rate floor. At fixed gain threshold, only the last mode can incur a first-order rate loss in the command radius. For a single varied stream, the point of the field ellipsoid nearest the origin determines the loss. With nonzero minimum overlap, the loss in squared field amplitude initially varies as the square root of the auxiliary current power. Coherent addition gives a smaller local exponent at finite power.

The sheet supports more modes as the rate constraint is relaxed, even when the peak cone power changes little. Coherent addition to the reference can cost a mode. Choosing a new minimum-power reference at each rate leaves less power for auxiliary radiation as the rate increases. On the array, the feed locations determine which currents can be excited. The weaker stream has both a smaller rate contribution and less overlap with the auxiliary subspace, and varying it costs less rate.

The conditional dimension counts directions at finite command amplitude, whereas Shannon spatial multiplexing degrees of freedom describe high-SNR capacity scaling. The rate analysis assumes fixed signaling and affine channel changes about a fixed reference. Additional reactive controls increased the local dimension of the single-feed sheet, yet none of the feasible commands tested reached the threshold. A finite-amplitude guarantee requires evaluating the nonlinear response over all admissible commands. The full-wave examples quantify far-field cone power, while detection and imaging would also require scene and receiver models.

\appendix[Proofs of Theorem~\ref{thm:single-stream-recovery} and Corollary~\ref{cor:power-scaling}]
\setlength{\abovedisplayskip}{7pt plus 1pt minus 1pt}
\setlength{\belowdisplayskip}{7pt plus 1pt minus 1pt}

In \eqref{eq:receive-support}, use $(x)_+^2=\max_{\alpha\ge0}(2\alpha x-\alpha^2)$ and set $\mathbf t=\alpha\mathbf b$. As $\mathcal K_{\mathbf A}$ is a cone, completing the square yields
\begin{equation}
\xi_s^\star=\min_{\mathbf t,\mathbf v}
\bigl(\|\mathbf a-\mathbf t\|^2+2\rho\|\mathbf B^\hT\mathbf t-\mathbf v\|\bigr).
\label{eq:field-current-distance}
\end{equation}
Here $\mathbf t\in\CC^{m_{\rm rx}}$ and all minima over $\mathbf v$ are taken in $\mathcal K_{\mathbf A}$. For a maximizing $\mathbf b_\star$ in \eqref{eq:receive-support}, take $\mathbf t=a_p^\star(\rho)\mathbf b_\star$ and $\mathbf v$ nearest to $\mathbf B^\hT\mathbf t$.

For $x\ge0$, $2\rho x=\min_{\mu_s\ge0}(\mu_s\rho^2+x^2/\mu_s)$, where the quotient at $\mu_s=0$ is zero for $x=0$ and $+\infty$ otherwise. Taking $x=\|\mathbf B^\hT\mathbf t-\mathbf v\|$ gives the minimizing multiplier
\begin{equation}
\mu_s^\star=\frac{a_p^\star(\rho)}{\rho}
\operatorname{dist}(\mathbf B^\hT\mathbf b_\star,\mathcal K_{\mathbf A}).
\label{eq:optimal-multiplier}
\end{equation}
Let $\mathbf T_{\mu_s}=\mathbf B^\hT\mathbf B+\mu_s\Id$. For fixed $\mathbf v$ and $\mu_s>0$, the minimizer in $\mathbf t$ is $\mathbf a-\mathbf B\mathbf T_{\mu_s}^{-1}(\mathbf h-\mathbf v)$. Substitution gives
\begin{equation}
\xi_s^\star=
\min_{\substack{\mu_s\ge0,\ \mathbf v\\
\mathbf h-\mathbf v\in\ran\mathbf T_{\mu_s}}}
\left[\mu_s\rho^2+
(\mathbf h-\mathbf v)^\hT\mathbf T_{\mu_s}^\dagger(\mathbf h-\mathbf v)\right].
\label{eq:current-loss-minimum}
\end{equation}
At $\mu_s=0$, the constraint $\mathbf B^\hT\mathbf t=\mathbf v$ requires $\mathbf h-\mathbf v\in\ran\mathbf B^\hT=\ran\mathbf T_0$. The minimum-norm solution for $\mathbf a-\mathbf t$ is $\mathbf B\mathbf T_0^\dagger(\mathbf h-\mathbf v)$, giving the same expression.

By \eqref{eq:single-stream-rate}, all $p$ modes are retained if and only if $\xi_s^\star\le\xi_s$. The quadratic term in \eqref{eq:current-loss-minimum} is the least $\|\mathbf y'\|^2$ subject to $\mathbf T_{\mu_s}^{1/2}\mathbf y'=\mathbf h-\mathbf v$. Thus $\|\mathbf y'\|^2\le\xi_s-\mu_s\rho^2$ for some feasible pair precisely when \eqref{eq:exact-single-stream} holds, including zero slack. For $S\in\mathcal S_p$ in $\mathbf v^\perp$, $\mu_s$ is the multiplier for $\|\mathbf w_E\|^2\le P$. At a worst command in the corresponding optimal subspace, stationarity gives $\mathbf P_S\mathbf B^\hT\mathbf e_\star=-\mu_s^\star\mathbf w_E^\star$.

\emph{Proof of Corollary~\ref{cor:power-scaling}.}
As the minimum of a fixed set of affine functions of $P$ with nonnegative slopes in \eqref{eq:current-loss-minimum}, $\xi_s^\star$ is nondecreasing and concave. Each minimizing line supports the curve from above, giving \eqref{eq:power-sensitivity} by differentiation of \eqref{eq:geometric-loss}.

Now consider $\xi_s^\star(\rho^2)$ as a function of $\rho$. By \eqref{eq:field-current-distance} it too is nondecreasing and concave. Since it vanishes at zero, its ratio to $\rho$ is nonincreasing. At a minimizing pair $(\mathbf t_\star,\mathbf v_\star)$ the supporting slope is $2\|\mathbf B^\hT\mathbf t_\star-\mathbf v_\star\|=2\rho\mu_s^\star$ by \eqref{eq:optimal-multiplier}. Conversely, inserting a minimizer of \eqref{eq:current-loss-minimum} and its minimizing $\mathbf t$ into the joint minimum gives equality in $2\rho x\le\mu_s P+x^2/\mu_s$. Supporting slopes cannot increase with $\rho$, which proves both bounds in \eqref{eq:power-scaling}.

For an optimal $S$, the nearest field $\mathbf e_\star$ gives a minimizing $\mathbf t_\star$ by the supporting-plane argument in Theorem~\ref{thm:single-stream-recovery}, also when $\mathbf e_\star=\mathbf0$. Thus \eqref{eq:field-current-distance} gives
\[
\xi_s^\star=\|\mathbf B\mathbf w_E^\star\|^2+2P\mu_s^\star .
\]
This proves \eqref{eq:power-exponent} since a positive loss requires a nonzero field change. Conversely, each nonzero minimizer yields $\mathbf b_\star=\mathbf t_\star/\|\mathbf t_\star\|$ in \eqref{eq:receive-support}. Taking $S$ attaining \eqref{eq:minimum-projection} for $\mathbf B^\hT\mathbf b_\star$ gives $\mathbf e_\star=\mathbf t_\star$ by equality in the support bound. For $\mathbf t_\star=\mathbf0$ both vanish. Thus $\|\mathbf a-\mathbf t_\star\|\le\rho\|\mathbf B\|_2$. As distance to a set is 1-Lipschitz, $\rho\mu_s^\star=\operatorname{dist}(\mathbf B^\hT\mathbf t_\star,\mathcal K_{\mathbf A})=\kappa+O(\rho)$. Substitution in \eqref{eq:field-current-distance} gives the stated expansion of $\xi_s^\star$.
\bibliographystyle{IEEEtran}
\bibliography{conditional_em_dof}

@article{liuisac2022,
  author = {F. Liu and others},
  title = {Integrated sensing and communications: Toward dual-functional wireless networks for {6G} and beyond},
  journal = {IEEE J. Sel. Areas Commun.},
  volume = {40},
  number = {6},
  pages = {1728--1767},
  month = jun,
  year = {2022},
  doi = {10.1109/JSAC.2022.3156632},
}

@article{liuradar2020,
  author = {X. Liu and T. Huang and N. Shlezinger and Y. Liu and J. Zhou and Y. C. Eldar},
  title = {Joint transmit beamforming for multiuser {MIMO} communications and {MIMO} radar},
  journal = {IEEE Trans. Signal Process.},
  volume = {68},
  pages = {3929--3944},
  year = {2020},
  doi = {10.1109/TSP.2020.3004739},
}

@article{zhangho2013,
  author = {R. Zhang and C. K. Ho},
  title = {{MIMO} broadcasting for simultaneous wireless information and power transfer},
  journal = {IEEE Trans. Wireless Commun.},
  volume = {12},
  number = {5},
  pages = {1989--2001},
  month = may,
  year = {2013},
  doi = {10.1109/TWC.2013.031813.120224},
}

@article{cheniscpt2024,
  author = {Y. Chen and H. Hua and J. Xu and D. W. K. Ng},
  title = {{ISAC} meets {SWIPT}: Multi-functional wireless systems integrating sensing, communication, and powering},
  journal = {IEEE Trans. Wireless Commun.},
  volume = {23},
  number = {8},
  pages = {8264--8280},
  month = aug,
  year = {2024},
  doi = {10.1109/TWC.2023.3348109},
}

@article{zhouiscpt2024,
  author = {Z. Zhou and X. Li and G. Zhu and J. Xu and K. Huang and S. Cui},
  title = {Integrating sensing, communication, and power transfer: Multiuser beamforming design},
  journal = {IEEE J. Sel. Areas Commun.},
  volume = {42},
  number = {9},
  pages = {2228--2242},
  month = sep,
  year = {2024},
  doi = {10.1109/JSAC.2024.3413996},
}

@article{clerckx2019,
  author = {B. Clerckx and R. Zhang and R. Schober and D. W. K. Ng and D. I. Kim and H. V. Poor},
  title = {Fundamentals of wireless information and power transfer: From {RF} energy harvester models to signal and system designs},
  journal = {IEEE J. Sel. Areas Commun.},
  volume = {37},
  number = {1},
  pages = {4--33},
  month = jan,
  year = {2019},
  doi = {10.1109/JSAC.2018.2872615},
}

@article{hunt2013,
  author = {J. Hunt and others},
  title = {Metamaterial apertures for computational imaging},
  journal = {Science},
  volume = {339},
  number = {6117},
  pages = {310--313},
  month = jan,
  year = {2013},
  doi = {10.1126/science.1230054},
}

@article{wangimaging2025,
  author = {M. Wang and W. Zhang and Z. Ren and S. Li and X. Zheng and X. Xue},
  title = {Frequency-comb-steered ultrawideband quasi-true-time-delay beamformer for integrated sensing and communication},
  journal = {Nature Commun.},
  volume = {16},
  month = aug,
  year = {2025},
  note = {Art. no. 7571},
  doi = {10.1038/s41467-025-62854-z},
}

@article{bucci1989,
  author = {O. M. Bucci and G. Franceschetti},
  title = {On the degrees of freedom of scattered fields},
  journal = {IEEE Trans. Antennas Propag.},
  volume = {37},
  number = {7},
  pages = {918--926},
  month = jul,
  year = {1989},
  doi = {10.1109/8.29386},
}

@article{miller2000,
  author = {D. A. B. Miller},
  title = {Communicating with waves between volumes: Evaluating orthogonal spatial channels and limits on coupling strengths},
  journal = {Appl. Opt.},
  volume = {39},
  number = {11},
  pages = {1681--1699},
  month = apr,
  year = {2000},
  doi = {10.1364/AO.39.001681},
}

@article{poon2005,
  author = {A. S. Y. Poon and R. W. Brodersen and D. N. C. Tse},
  title = {Degrees of freedom in multiple-antenna channels: A signal space approach},
  journal = {IEEE Trans. Inf. Theory},
  volume = {51},
  number = {2},
  pages = {523--536},
  month = feb,
  year = {2005},
  doi = {10.1109/TIT.2004.840892},
}

@article{gustafsson2025,
  author = {M. Gustafsson},
  title = {Degrees of freedom for radiating systems},
  journal = {IEEE Trans. Antennas Propag.},
  volume = {73},
  number = {2},
  pages = {1028--1038},
  month = feb,
  year = {2025},
  doi = {10.1109/TAP.2024.3524437},
}

@article{gustafssonshadow2025,
  author = {M. Gustafsson},
  title = {Shadow area and degrees of freedom for free-space communication},
  journal = {IEEE J. Sel. Areas Inf. Theory},
  volume = {6},
  pages = {325--337},
  year = {2025},
  doi = {10.1109/JSAIT.2025.3600363},
}

@article{ehrenborg2021,
  author = {C. Ehrenborg and M. Gustafsson and M. Capek},
  title = {Capacity bounds and degrees of freedom for {MIMO} antennas},
  journal = {IEEE Trans. Antennas Propag.},
  volume = {69},
  number = {9},
  pages = {5388--5400},
  month = sep,
  year = {2021},
  doi = {10.1109/TAP.2021.3069432},
}

@article{kuang2025,
  author = {Z. Kuang and D. A. B. Miller and O. D. Miller},
  title = {Bounds on the coupling strengths of communication channels and their information capacities},
  journal = {IEEE Trans. Antennas Propag.},
  volume = {73},
  number = {6},
  pages = {3959--3974},
  month = jun,
  year = {2025},
  doi = {10.1109/TAP.2025.3533263},
}

@article{hua2024,
  author = {H. Hua and T. X. Han and J. Xu},
  title = {{MIMO} integrated sensing and communication: {CRB}-rate tradeoff},
  journal = {IEEE Trans. Wireless Commun.},
  volume = {23},
  number = {4},
  pages = {2839--2854},
  month = apr,
  year = {2024},
  doi = {10.1109/TWC.2023.3303326},
}

@article{xiong2023,
  author = {Y. Xiong and F. Liu and Y. Cui and W. Yuan and T. X. Han and G. Caire},
  title = {On the fundamental tradeoff of integrated sensing and communications under {Gaussian} channels},
  journal = {IEEE Trans. Inf. Theory},
  volume = {69},
  number = {9},
  pages = {5723--5751},
  month = sep,
  year = {2023},
  doi = {10.1109/TIT.2023.3284449},
}

@article{zhao2026,
  author = {B. Zhao and C. Ouyang and X. Zhang and H. Shin and Y. Liu},
  title = {Downlink and uplink {ISAC} in continuous-aperture array ({CAPA}) systems},
  journal = {IEEE Trans. Wireless Commun.},
  volume = {25},
  pages = {3592--3609},
  year = {2026},
  doi = {10.1109/TWC.2025.3605158},
}

@misc{liucapa2026,
  author = {H. Liu and Q. Li},
  title = {{CAPA} beamforming for extended-target {ISAC}: Finite-rank solution structure and adaptive electromagnetic-mode enrichment},
  howpublished = {arXiv:2610.15302},
  eprint = {2610.15302},
  archivePrefix = {arXiv},
  month = oct,
  year = {2026},
}

@article{attiah2026,
  author = {K. M. Attiah and W. Yu},
  title = {How many simultaneous beamformers are needed for integrated sensing and communications?},
  journal = {IEEE Trans. Inf. Theory},
  volume = {72},
  number = {10},
  pages = {7500--7525},
  month = oct,
  year = {2026},
  doi = {10.1109/TIT.2026.3704936},
}

@inproceedings{babaei2013,
  author = {A. Babaei and W. H. Tranter and T. Bose},
  title = {A nullspace-based precoder with subspace expansion for radar/communications coexistence},
  booktitle = {Proc. IEEE Global Commun. Conf. (GLOBECOM)},
  year = {2013},
  pages = {3487--3492},
  doi = {10.1109/GLOCOM.2013.6831613},
}

@article{lee2026spatial,
  author = {B. Lee and H. Kim and D. J. Love and J. V. Krogmeier},
  title = {Spatial-division {ISAC}: A practical waveform design strategy via null-space superimposition},
  journal = {IEEE Trans. Wireless Commun.},
  volume = {25},
  pages = {6837--6851},
  year = {2026},
  doi = {10.1109/TWC.2025.3627260},
}

@article{maeng2026robust,
  author = {J. Maeng and K. Han},
  title = {Robust beamforming design for integrated sensing and communications with mutual coupling effect},
  journal = {IEEE Wireless Commun. Lett.},
  volume = {15},
  pages = {6303--6307},
  year = {2026},
  doi = {10.1109/LWC.2026.3748266},
}

@article{kurs2007,
  author = {A. Kurs and A. Karalis and R. Moffatt and J. D. Joannopoulos and P. Fisher and M. Solja\v{c}i\'c},
  title = {Wireless power transfer via strongly coupled magnetic resonances},
  journal = {Science},
  volume = {317},
  number = {5834},
  pages = {83--86},
  month = jul,
  year = {2007},
  doi = {10.1126/science.1143254},
}

@book{colton2019,
  author = {D. Colton and R. Kress},
  title = {Inverse Acoustic and Electromagnetic Scattering Theory},
  edition = {4},
  address = {Cham, Switzerland},
  publisher = {Springer},
  year = {2019},
}

@article{devaney1973,
  author = {A. J. Devaney and E. Wolf},
  title = {Radiating and nonradiating classical current distributions and the fields they generate},
  journal = {Phys. Rev. D},
  volume = {8},
  number = {4},
  pages = {1044--1047},
  month = aug,
  year = {1973},
  doi = {10.1103/PhysRevD.8.1044},
}

@book{horn2013,
  author = {R. A. Horn and C. R. Johnson},
  title = {Matrix Analysis},
  edition = {2},
  address = {Cambridge, U.K.},
  publisher = {Cambridge Univ. Press},
  year = {2013},
}

@article{telatar1999,
  author = {E. Telatar},
  title = {Capacity of multi-antenna {Gaussian} channels},
  journal = {Eur. Trans. Telecommun.},
  volume = {10},
  number = {6},
  pages = {585--595},
  year = {1999},
  doi = {10.1002/ett.4460100604},
}

@article{mirsky1960,
  author = {L. Mirsky},
  title = {Symmetric gauge functions and unitarily invariant norms},
  journal = {Quart. J. Math.},
  volume = {11},
  number = {1},
  pages = {50--59},
  year = {1960},
  doi = {10.1093/qmath/11.1.50},
}

@article{polik2007,
  author = {I. P{\'o}lik and T. Terlaky},
  title = {A survey of the {S}-lemma},
  journal = {SIAM Rev.},
  volume = {49},
  number = {3},
  pages = {371--418},
  year = {2007},
  doi = {10.1137/S003614450444614X},
}

@article{more1983,
  author = {J. J. Mor{\'e} and D. C. Sorensen},
  title = {Computing a trust region step},
  journal = {SIAM J. Sci. Stat. Comput.},
  volume = {4},
  number = {3},
  pages = {553--572},
  month = sep,
  year = {1983},
  doi = {10.1137/0904038},
}

@article{wallace2004,
  author = {J. W. Wallace and M. A. Jensen},
  title = {Mutual coupling in {MIMO} wireless systems: A rigorous network theory analysis},
  journal = {IEEE Trans. Wireless Commun.},
  volume = {3},
  number = {4},
  pages = {1317--1325},
  month = jul,
  year = {2004},
  doi = {10.1109/TWC.2004.830854},
}

@article{kalis2008,
  author = {A. Kalis and A. G. Kanatas and C. B. Papadias},
  title = {A novel approach to {MIMO} transmission using a single {RF} front end},
  journal = {IEEE J. Sel. Areas Commun.},
  volume = {26},
  number = {6},
  pages = {972--980},
  month = aug,
  year = {2008},
  doi = {10.1109/JSAC.2008.080813},
}

@article{barousis2011,
  author = {V. I. Barousis and A. G. Kanatas},
  title = {Aerial degrees of freedom of parasitic arrays for single {RF} front-end {MIMO} transceivers},
  journal = {Prog. Electromagn. Res. B},
  volume = {35},
  pages = {287--306},
  year = {2011},
  doi = {10.2528/PIERB11092904},
}

@article{alrabadi2012,
  author = {O. N. S. Alrabadi and J. Perruisseau-Carrier and A. Kalis},
  title = {{MIMO} transmission using a single {RF} source: Theory and antenna design},
  journal = {IEEE Trans. Antennas Propag.},
  volume = {60},
  number = {2},
  pages = {654--664},
  month = feb,
  year = {2012},
  doi = {10.1109/TAP.2011.2173429},
}

@book{balanis2016,
  author = {C. A. Balanis},
  title = {Antenna Theory: Analysis and Design},
  edition = {4},
  address = {Hoboken, NJ, USA},
  publisher = {Wiley},
  year = {2016},
}

@book{harrington1993,
  author = {R. F. Harrington},
  title = {Field Computation by Moment Methods},
  address = {Piscataway, NJ, USA},
  publisher = {IEEE Press},
  year = {1993},
}

@article{rao1982,
  author = {S. M. Rao and D. R. Wilton and A. W. Glisson},
  title = {Electromagnetic scattering by surfaces of arbitrary shape},
  journal = {IEEE Trans. Antennas Propag.},
  volume = {30},
  number = {3},
  pages = {409--418},
  month = may,
  year = {1982},
  doi = {10.1109/TAP.1982.1142818},
}

@article{pozar1982,
  author = {D. M. Pozar},
  title = {Input impedance and mutual coupling of rectangular microstrip antennas},
  journal = {IEEE Trans. Antennas Propag.},
  volume = {30},
  number = {6},
  pages = {1191--1196},
  month = nov,
  year = {1982},
  doi = {10.1109/TAP.1982.1142934},
}

@article{kurokawa1965,
  author = {K. Kurokawa},
  title = {Power waves and the scattering matrix},
  journal = {IEEE Trans. Microw. Theory Techn.},
  volume = {13},
  number = {2},
  pages = {194--202},
  month = mar,
  year = {1965},
  doi = {10.1109/TMTT.1965.1125964},
}
\end{document}